\pdfoutput=1
\documentclass[times,twocolumn,final]{elsarticle}
\usepackage{cnf}
\makeatletter
\def\snm#1{#1}
\AtBeginDocument{\def\ps@headings{%
   \def\@evenhead{{\titleheaderfont\rlap{\thepage}%
      \hfill\@verso\,/\,Preprint submitted to Combustion and Flame\hfill\mbox{}}}%
   \def\@oddhead{{\titleheaderfont\mbox{}%
      \hfill\@verso\,/\,Preprint submitted to Combustion and Flame\hfill\llap{\thepage}}}%
   \let\@oddfoot\relax
   \let\@evenfoot\@oddfoot}\pagestyle{headings}}
\makeatother
\usepackage{amsmath}
\usepackage{amssymb}
\usepackage{latexsym}
\usepackage{booktabs}
\usepackage{graphicx}
\usepackage{url}
\usepackage{xcolor}
\usepackage{hyperref}
\hypersetup{hidelinks}
\usepackage[switch,pagewise]{lineno}
\newcommand*\patchAmsMathEnvironmentForLineno[1]{%
  \expandafter\let\csname old#1\expandafter\endcsname\csname #1\endcsname
  \expandafter\let\csname oldend#1\expandafter\endcsname\csname end#1\endcsname
  \renewenvironment{#1}{\linenomath\csname old#1\endcsname}{\csname oldend#1\endcsname\endlinenomath}}
\newcommand*\patchBothAmsMathEnvironmentsForLineno[1]{%
  \patchAmsMathEnvironmentForLineno{#1}\patchAmsMathEnvironmentForLineno{#1*}}
\AtBeginDocument{%
  \patchBothAmsMathEnvironmentsForLineno{equation}%
  \patchBothAmsMathEnvironmentsForLineno{align}%
  \patchBothAmsMathEnvironmentsForLineno{flalign}%
  \patchBothAmsMathEnvironmentsForLineno{alignat}%
  \patchBothAmsMathEnvironmentsForLineno{gather}%
  \patchBothAmsMathEnvironmentsForLineno{multline}}

\biboptions{numbers,sort&compress}

\journal{Combustion and Flame}

\begin{document}

\verso{S.N.J. Schepers et al.}

\begin{frontmatter}

\title{FGM modeling of thermo-diffusively unstable ammonia--hydrogen flames}

\author[1]{Stijn N.J. \snm{Schepers}\corref{cor1}}
\cortext[cor1]{Corresponding author.}
\emailauthor{s.n.j.schepers@tue.nl}{Stijn N.J. Schepers}
\author[1]{Jeroen A. \snm{van Oijen}}

\address[1]{Eindhoven University of Technology, Department of Mechanical Engineering, Dominee Theodor Fliednerstraat 2, 5631 BN Eindhoven, The Netherlands}

\begin{abstract}
Lean ammonia--hydrogen flames are thermo-diffusively (TD) unstable due to the preferential diffusion of hydrogen, which locally changes both the elemental composition and the enthalpy. In this work, the Flamelet-Generated Manifold (FGM) method is applied to a two-dimensional (2-D) planar TD unstable ammonia--hydrogen--air flame ($\phi = 0.4$, 60 vol\% H$_2$ in the fuel), and four manifolds are compared to detailed chemistry (DC). A conventional 2-D manifold, based on equivalence ratio variations at a fixed blend composition, is compared to new manifolds constructed from unstretched flamelets whose inlet conditions are set such that they reproduce the theoretical burnt-side element mass fractions and enthalpy of stretched flamelets: 1) a manifold with stretch-based inlet element mass fractions but a fixed inlet temperature, 2) a manifold in which the changes in element mass fractions and enthalpy are both included, coupled through the stretch rate, and 3) a 3-D manifold with enthalpy as an independent control variable. The manifolds are compared in simulations of 1-D stretched flat flames and of TD unstable flames in the linear and non-linear regime. With the conventional manifold, the consumption rate per unit flame length of the unstable flame is underpredicted by 25\%. When the changes in element mass fractions and enthalpy are included in the 2-D manifold, this error reduces to 3\%, and when enthalpy is used as an additional dimension, such that it can vary independently, to less than 1\%. Although both manifolds give the same response to stretch in flat flames, only the 3-D manifold closely follows the DC dispersion relation and reproduces the cell size within 5\%. Representing both the local elemental composition and the enthalpy in the manifold improves the prediction of the local burning rate, while the remaining differences in the global consumption speed are governed by the cell dynamics.
\end{abstract}


\end{frontmatter}

\section*{Novelty and significance statement}
Current FGM approaches for ammonia--hydrogen flames account for the preferential diffusion of hydrogen through variations of the equivalence ratio at a fixed blend composition, which strongly underpredicts the response of thermo-diffusively unstable flames to stretch. This work introduces manifolds of unstretched flamelets whose inlet element mass fractions and enthalpy reproduce the theoretical burnt states of stretched flamelets, such that the elemental composition varies consistently with the Lewis numbers of the fuel components without increasing the manifold dimension. The approach applies to any fuel blend with components of different Lewis numbers. This work further shows that matching the Markstein number of 1-D stretched flames does not guarantee the correct dispersion relation and burning rate of unstable flames, which require enthalpy as an independent control variable.

\section{Introduction\label{sec:introduction}}

Ammonia is considered as a carbon-free hydrogen carrier, and partially cracked ammonia, i.e., an ammonia--hydrogen blend, is a promising fuel for power generation \cite{Kobayashi2019ScienceCombustion,ValeraMedina2018AmmoniaPower}. Since the reactivity of pure ammonia is low, hydrogen is added to increase the burning velocity and flame stability. The laminar burning velocity of ammonia--hydrogen mixtures increases strongly with the hydrogen fraction \cite{Ichikawa2015LaminarPressures,Zitouni2023InfluenceLength}, while the Markstein length of lean mixtures first decreases up to a hydrogen fraction of 30--40\% and increases again for higher hydrogen fractions \cite{Zitouni2023InfluenceLength}.

Lean premixed hydrogen--air flames are subject to strong preferential diffusion effects, because the Lewis number of hydrogen ($\mathrm{Le}_{\mathrm{H}_2} \approx 0.3$) is significantly lower than unity. Matalon et al.~\cite{Matalon2003HydrodynamicOrders} derived an asymptotic theory for the coupling between the Darrieus--Landau and the Thermo-Diffusive (TD) instability, and found that TD effects are destabilizing when the effective Lewis number of the mixture is below a critical value. TD unstable hydrogen--air flames have since been studied extensively \cite{Altantzis2012HydrodynamicFlames,Berger2019CharacteristicFlames,Berger2022Part1,Berger2022Part2,Berger2023FlameFlames,Creta2020PropagationInstabilities,Howarth2022AnFlames,Howarth2023Thermodiffusively-unstablePoints}. In positively-curved flame segments, the fast-diffusing hydrogen is focused into the reaction zone, which locally increases the equivalence ratio, the flame temperature and the burning rate, whereas negatively-curved segments are depleted. Berger et al.~\cite{Berger2022Part2} showed that the flame speed enhancement in the non-linear regime correlates with the maximum growth rate in the linear regime.

When hydrogen is blended with another fuel, preferential diffusion not only changes the local equivalence ratio, but also the ratio between the fuel components, since their Lewis numbers differ. The response of such blends to stretch is commonly described by an effective Lewis number of the fuel mixture \cite{Law2005CellularExperiment,Dinkelacker2011ModellingApproach,Bouvet2013OnMixtures}. For ammonia--hydrogen blends, Gaucherand et al.~\cite{Gaucherand2023IntrinsicPressure} found that very lean mixtures are TD unstable regardless of the ammonia content, and that the preferential diffusion of hydrogen results in local enrichment and enhanced consumption rates in turbulent flames \cite{Gaucherand2024DNSEffects}. Lehmann et al.\ found the strongest TD instabilities at a hydrogen fuel fraction of 40\% \cite{Lehmann2025LSA}, and a significant increase of nitric oxide (NO) formation in positively-curved flame segments \cite{Lehmann2025NO}, while D'Alessio et al.~\cite{DAlessio2024Soret} showed that both Soret diffusion and pressure promote the instability. According to the stretch theory of de Goey and ten Thije Boonkkamp~\cite{deGoey1999FlameletStretch}, the mass burning rate of a flamelet depends on the element mass fractions and enthalpy at the burnt side, which change through the combined effect of preferential diffusion and stretch. For hydrogen flames, this results in an increase of $Z_\mathrm{H}$, which corresponds to an increase of the equivalence ratio. For ammonia--hydrogen blends, ammonia ($\mathrm{Le} \approx 1$) diffuses much slower than hydrogen, such that mainly the hydrogen element mass fraction increases, and the local elemental composition varies along the flame front. These studies were performed with detailed chemistry (DC), which is computationally expensive for ammonia mechanisms.

Flamelet-based reduced chemistry models, such as Flamelet-Generated Manifolds (FGM) \cite{vanOijen2000ModellingManifolds,VanOijen2016}, Flamelet/Progress Variable \cite{Pierce2004Progress-variableCombustion} and Flame Prolongation of Intrinsic Low-Dimensional Manifolds (ILDM) \cite{Gicquel2000LAMINARDIFFUSION}, reduce the computational cost by orders of magnitude. In FGM, the thermo-chemical state is parameterized by a small set of control variables, whose number depends on the physics that has to be captured \cite{VanOijen2016}. A progress variable describes the reaction progress, and is sufficient for adiabatic premixed flames with unity Lewis numbers. Additional control variables are added only where needed: enthalpy to account for heat loss, and a mixture fraction or element mass fraction to account for variations in mixture composition, caused by fuel stratification or by preferential diffusion \cite{vanOijen2002ModellingMethod,VanOijen2016}. However, since heat and species diffuse at different rates, preferential diffusion also changes the local enthalpy in adiabatic flames \cite{VanOijen2016}, such that enthalpy can be required as a control variable even without heat loss. Numerous attempts have been made to include preferential diffusion in the control variable transport equations \cite{DeSwart2010InclusionManifolds,Donini2015DifferentialFlames,Regele2013AFlames,Schlup2019ReproducingFlames,Abtahizadeh2015DevelopmentFlames,Mukundakumar2021AFlames,Zhang2021LargeStretch,Kai2023LESEffect,Bottler2022FlameletMixtures,PerezSanchez2025AssessmentFlames}, and tabulated chemistry has been applied to TD unstable hydrogen--air flames \cite{Bottler2023FlameletFlames,Fortes2025AnalysisModel,Schepers2025FGMFlames}. B\"ottler et al.~\cite{Bottler2023FlameletFlames} showed that including curvature variations in the manifold improves the prediction of the cellular flame front, and Fortes et al.~\cite{Fortes2025AnalysisModel} captured the global flame descriptors within 10\% with a progress variable--mixture fraction manifold. In earlier work \cite{Schepers2025FGMFlames}, the authors reduced the full preferential diffusion term to the contributions of a small set of major species, and showed that the selection of these species is decisive: when enthalpy is a control variable, the cross-diffusion of the H-radical has to be included in its preferential diffusion term to correctly predict the flame shape and dynamics. For ammonia, flamelet models including differential diffusion have been applied to ammonia--air flames \cite{Kai2024FGMAmmonia} and to partially premixed ammonia--hydrogen--nitrogen jet flames \cite{Guo2025FlameletNH3H2N2}. Liang et al.~\cite{Liang2026FGMNH3H2N2} added a transported mixture fraction with preferential diffusion to a manifold of flamelets with varying equivalence ratio at a fixed blend composition, and improved the prediction of the reaction rate and quenching distance of NH$_3$/H$_2$/N$_2$ flames near a cooled wall.

The aforementioned studies focus on how preferential diffusion is included in the transport equations. Equally important, however, is which thermo-chemical states are contained in the manifold. An a-priori analysis of a TD unstable hydrogen flame showed that its local states in the space of hydrogen element mass fraction and enthalpy are roughly followed by unstretched flamelets with preferential diffusion at varying equivalence ratio, whereas adding the strain rate and curvature as control variables did not necessarily improve the prediction \cite{Wen2022FlamePressure}. For pure hydrogen, the manifold is generally constructed from unstretched flamelets with varying inlet equivalence ratio and enthalpy \cite{Mukundakumar2021AFlames,Schepers2025FGMFlames}, since an increase of $Z_\mathrm{H}$ corresponds to an increase of the equivalence ratio. For fuel blends with mixed Lewis numbers this is not the case. The conventional approach, i.e., varying the equivalence ratio at a fixed blend composition \cite{Vreman2009DirectReduction,Liang2026FGMNH3H2N2}, implicitly assumes that the ratio between the fuel components is fixed, whereas hydrogen diffuses much faster than ammonia. Adding a second element mass fraction as control variable allows the fuel components to vary independently, but increases the dimension of the manifold, which is mostly populated with states that are never reached. Van Oijen et al.~\cite{VanOijen2016} derived, by integrating the element and enthalpy conservation equations over a stretched flamelet, how the element mass fractions and enthalpy of the burnt mixture change with stretch. These relations can be used to construct a manifold from unstretched flamelets whose inlet element mass fractions and enthalpy are set such that they reproduce the theoretical burnt-side values of stretched flamelets. The flamelets themselves are not stretched; only their inlet conditions are modified, such that the element mass fractions vary consistently with the Lewis numbers of the fuel components. Since all variations of $Z_j$ and $h$ are coupled through a single parameter, the stretch rate, this does not increase the dimension of the manifold. Whether the enthalpy then has to be an independent control variable is not evident. For pure hydrogen, a 2-D manifold without enthalpy already captured the flame dynamics well, and including enthalpy as an additional control variable only slightly improved the burning rate, provided that the H-radical was included in its preferential diffusion term \cite{Schepers2025FGMFlames}. In ammonia--hydrogen blends, however, the enthalpy is affected by both the fast-diffusing hydrogen and the slowly diffusing ammonia, such that it is not clear whether it follows the local hydrogen content.

A further question is how a manifold should be assessed. Preferential diffusion models are often assessed with one-dimensional stretched flames, in which the response to weak stretch is characterized by the Markstein number. In the hydrodynamic theory, which is valid for perturbation wavelengths much larger than the flame thickness, the dispersion relation is governed by the same effective Lewis number and Zeldovich number that determine the Markstein number \cite{Matalon2003HydrodynamicOrders}. However, the most unstable wavelength of TD unstable lean flames is only a few flame thicknesses \cite{Berger2022Part2}, such that the inner flame structure itself is perturbed. Hence, a manifold that reproduces the Markstein number does not necessarily reproduce the dynamics of TD unstable flames.

To the authors' knowledge, the performance of FGM for TD unstable ammonia--hydrogen flames has not yet been systematically assessed, and it is unknown which manifold dimensions are required to capture their strong local variations in composition and enthalpy, and whether 1-D stretched flames suffice to assess these manifolds. In this work, new manifolds are constructed from unstretched flamelets with such stretch-based inlet conditions, and a 2-D planar TD unstable ammonia--hydrogen--air flame ($\phi = 0.4$, $X_{\mathrm{H_2}} = 0.6$ in the fuel) is simulated with DC and four manifolds of increasing complexity: a conventional manifold in which the equivalence ratio is varied (FGM-$\phi$), a manifold with stretch-based inlet element mass fractions (FGM-$Z_j$), a 2-D manifold in which also the inlet enthalpy is stretch-based, such that the enthalpy is coupled to the element mass fractions (FGM-$Z_j/h$ 2D), and a 3-D manifold in which the enthalpy is an independent control variable (FGM-$Z_j{,}h$ 3D). The models are compared through the Markstein number of 1-D stretched flames, the dispersion relation in the linear regime, and the consumption rate, cell size and local thermo-chemical states in the non-linear regime. Section~\ref{sec:numerical_model} presents the control variable equations and the construction of the manifolds, Section~\ref{sec:results} the results in the three regimes, and Section~\ref{sec:conclusions} the conclusions.

\section{Numerical Model\label{sec:numerical_model}}

\subsection{Control variable equations\label{subsec:cv}}

\begin{figure}[ht!]
\centering
\includegraphics[width=\columnwidth]{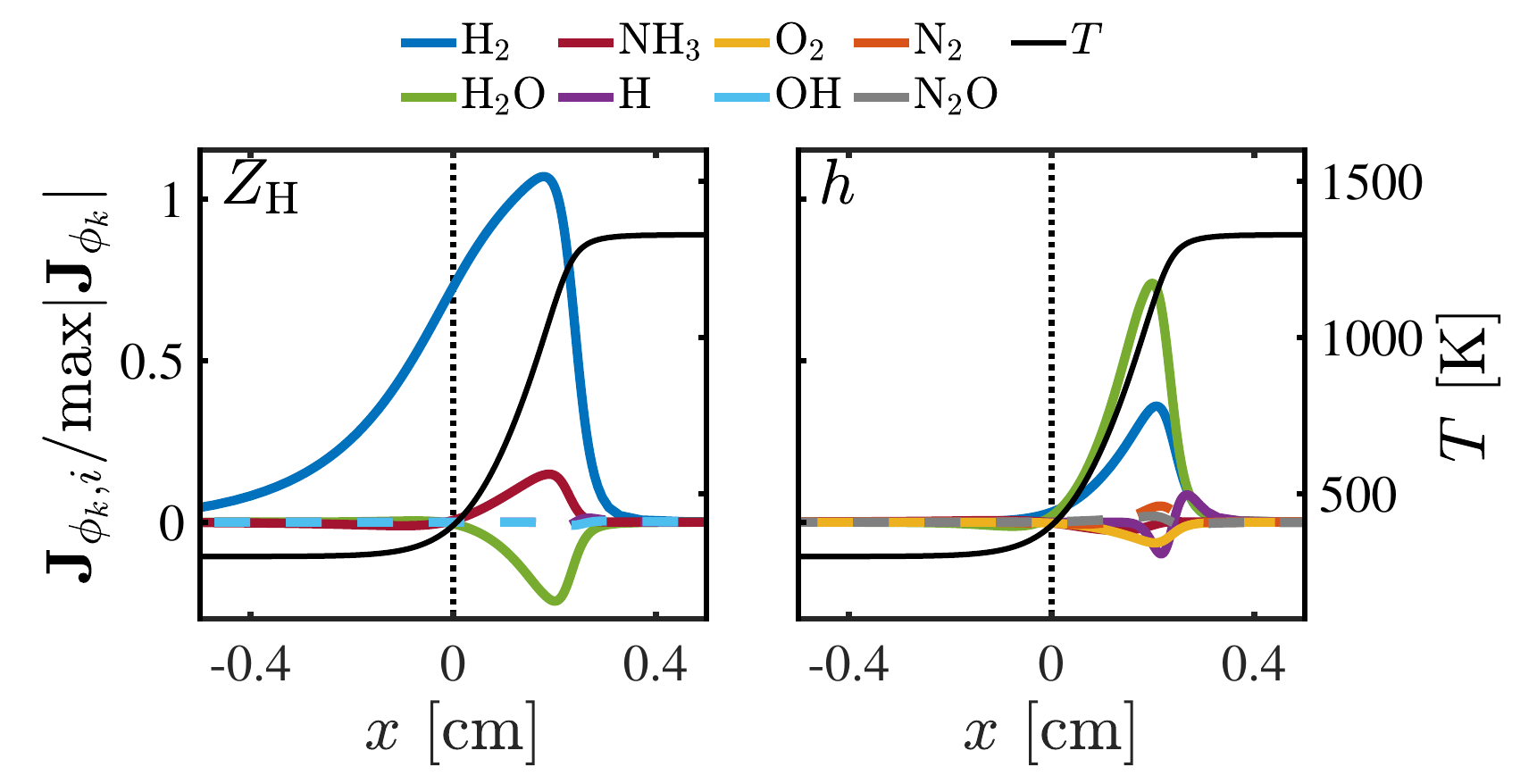}
\vspace{4pt}
\caption{Species contributions to the preferential diffusion flux of $Z_\mathrm{H}$ (left) and $h$ (right), normalized by the maximum of the total flux, in the unstretched DC flamelet ($\phi = 0.4$, $X_{\mathrm{H_2}} = 0.6$). Solid: major species; dashed: other species. The dotted line indicates $T = 400$~K.}
\label{fig:majorSpecies}
\end{figure}

The FGM framework is similar to the one presented by Schepers and van Oijen \cite{Schepers2025FGMFlames}. A general control variable $\phi_k$ is transported according to
\begin{equation}
\label{eq:cv}
\begin{split}
\frac{\partial\left(\rho \phi_k\right)}{\partial t} &+ \nabla\cdot\left(\rho \mathbf{u} \phi_k\right) - \nabla\cdot\left(\frac{\lambda}{c_p}\nabla \phi_k\right) \\
&= -\nabla\cdot \mathbf{J}_{\phi_k} + S_{\phi_k} + \dot{\omega}_{\phi_k}\;,
\end{split}
\end{equation}
where $\dot{\omega}_{\phi_k}$ is the source term and $\mathbf{J}_{\phi_k}$ the preferential diffusion flux. With mixture-averaged diffusion driven by mole fraction gradients and thermal (Soret) diffusion, it reads
\begin{equation}
\label{eq:Jcv}
\begin{split}
\mathbf{J}_{\phi_k} = &- \sum_{i=1}^{N_s} \Lambda_{k,i}\, c_{\phi_k,i}\left(\rho D_i - \frac{\lambda}{c_p}\right)\nabla Y_i \\
&- \left(\sum_{i=1}^{N_s} \Lambda_{k,i}\, c_{\phi_k,i}\,\frac{\rho D_i Y_i}{\bar{M}}\right)\nabla \bar{M} \\
&- \left(\frac{\rho}{T}\sum_{i=1}^{N_s} \Lambda_{k,i}\, c_{\phi_k,i} D_i^T Y_i\right) \nabla T\;.
\end{split}
\end{equation}
Here, $c_{\phi_k,i}$ is the control variable coefficient of species $i$, $\bar{M}$ the mean molar mass, and $\Lambda_{k,i} = 1$ for the major species of $\phi_k$ and $0$ otherwise. The major species of a control variable are the few species that dominate its preferential diffusion flux. Only for these species are the mass fractions and preferential diffusion coefficients stored in the manifold, such that only their contribution to the flux is evaluated directly, with the gradients of their mass fractions computed from the tabulated values. As in \cite{Schepers2025FGMFlames}, they are selected as the species with the largest contributions to the preferential diffusion flux in the unstretched flamelet. The first term is the mass diffusion driven by the mass fraction gradients, the second term follows from writing the mole fraction gradient that drives the diffusion as $\nabla X_i = (\bar{M}/M_i)(\nabla Y_i + Y_i\nabla\bar{M}/\bar{M})$, and the third term is the thermal diffusion. All three terms are evaluated for the major species only, i.e., the complete diffusion flux of each major species is retained, and the contribution of the remaining species is gathered in the closure source term $S_{\phi_k}$, which is pre-computed from the flamelets \cite{Schepers2025FGMFlames}. The bracketed coefficients of $\nabla\bar{M}$ and $\nabla T$ depend only on the local thermo-chemical state, and are pre-computed from the flamelets and stored in the manifold. The mean molar mass term is often neglected, but is retained here since it was found to slightly improve the prediction of the laminar flame speed and Markstein number of 1-D flames compared to DC. Three control variables are used: a progress variable $\mathcal{Y}$, constructed from H$_2$O and H$_2$ weighted by the inverse of their molar masses, with major species $\{\mathrm{H_2},\mathrm{H_2O}\}$, such that its preferential diffusion flux is included exactly ($S_\mathcal{Y} = 0$); the hydrogen element mass fraction $Z_\mathrm{H}$, with major species $\{\mathrm{H_2},\mathrm{H_2O},\mathrm{NH_3}\}$; and, for the 3-D manifold only, the enthalpy $h$, with major species $\{\mathrm{H},\mathrm{H_2},\mathrm{H_2O},\mathrm{NH_3},\mathrm{O_2}\}$. The species contributions to the preferential diffusion fluxes of $Z_\mathrm{H}$ and $h$ in the unstretched flamelet are shown in Fig.~\ref{fig:majorSpecies}. The selected major species cover 99\% of the integrated flux of $Z_\mathrm{H}$, which is dominated by H$_2$, and 91\% of that of $h$, which is dominated by H$_2$O and H$_2$.

\subsection{Tabulation\label{subsec:tabulation}}

All manifolds are constructed from one-dimensional, unstretched, premixed flamelets computed with Chem1D \cite{Somers1994Chem1D}; the manifolds differ only in the inlet conditions of these flamelets. For FGM-$\phi$, the inlet equivalence ratio is varied at a fixed blend composition. For the manifolds with stretch-based inlet conditions, FGM-$Z_j$, FGM-$Z_j/h$ 2D and FGM-$Z_j{,}h$ 3D, hereafter referred to as stretched-inlet manifolds, the inlet conditions follow from the relations of Van Oijen et al.~\cite{VanOijen2016}. Integrating the element and enthalpy conservation equations along the flamelet coordinate $s$, and assuming a constant stretch rate $K$ and flame surface area, gives the burnt element mass fractions $Z_j$ and enthalpy $h$ of a flat stretched flamelet,
\begin{equation}
\label{eq:stretchZ}
Z_{j,b} = Z_{j,u} - \frac{K}{m_b} \int_{s_u}^{s_b}\rho \left(Z_j - Z_{j,u}\right) \mathrm{d}s\;,
\end{equation}
\begin{equation}
\label{eq:stretchh}
h_{b} = h_{u} - \frac{K}{m_b} \int_{s_u}^{s_b}\rho \left(h - h_{u}\right) \mathrm{d}s\;,
\end{equation}
with $j \in \{\mathrm{H},\mathrm{O},\mathrm{N}\}$ and $m_b$ the mass burning rate. Both $m_b$ and the integrals are evaluated for the reference flamelet, i.e., the unstretched flamelet of the nominal mixture ($\mathrm{Ka} = 0$), which is valid for weak stretch. The stretch rate is expressed as a Karlovitz number $\mathrm{Ka} = K\tau_F$, with $\tau_F = l_F/s_L$ the flame time, $l_F$ the thermal flame thickness and $s_L$ the laminar burning velocity of the reference flamelet. By varying $\mathrm{Ka}$, a set of theoretical burnt states $(Z_{j,b}, h_b)$ of stretched flamelets is obtained, which is imposed as the inlet conditions of a set of unstretched flamelets. Since the element mass fractions and enthalpy of an unstretched flamelet are conserved from inlet to outlet, each of these flamelets has the same burnt element mass fractions (and, for FGM-$Z_j/h$ 2D, enthalpy) as the corresponding stretched flamelet, such that its reaction layer burns the mixture that is reached under stretch. Hence, no stretched flamelets are computed; instead, the inlet conditions are used to include the changes in $Z_{j,b}$ and $h_b$ caused by stretch. Moreover, $\mathrm{Ka}$ only serves to generate the set of inlet conditions: it is not a control variable, and the manifolds are parameterized by $\mathcal{Y}$ and $Z_\mathrm{H}$ and, for the 3-D manifold, $h$. The inlet mass fractions follow from the element mass fractions. Since oxygen is only contained in O$_2$, hydrogen in H$_2$ and NH$_3$, and nitrogen in NH$_3$ and N$_2$,
\begin{equation}
\label{eq:inletSpecies}
\begin{gathered}
Z_\mathrm{O} = Y_{\mathrm{O}_2}\;, \quad Z_\mathrm{H} = Y_{\mathrm{H}_2} + w_{\mathrm{H},\mathrm{NH}_3} Y_{\mathrm{NH}_3}\;, \\
Z_\mathrm{N} = w_{\mathrm{N},\mathrm{NH}_3} Y_{\mathrm{NH}_3} + Y_{\mathrm{N}_2}\;,
\end{gathered}
\end{equation}
with $w_{j,i}$ the mass fraction of element $j$ in species $i$. For fuel blends in which each fuel component contains an element that the other components do not, e.g., CH$_4$/H$_2$, the inlet composition follows uniquely from the element mass fractions. For NH$_3$/H$_2$, however, NH$_3$ consists of the same elements as H$_2$ and N$_2$, such that Eq.~(\ref{eq:inletSpecies}) gives three relations for four unknown inlet mass fractions. An increase of $Z_\mathrm{H}$ can then be represented either by more H$_2$, or by more NH$_3$ together with less N$_2$, and an additional constraint is required to choose between the two. In a stretched flame, the increase of $Z_\mathrm{H}$ is mainly caused by the preferential diffusion of H$_2$, which carries 86\% of the preferential diffusion flux of $Z_\mathrm{H}$, compared to 5\% for NH$_3$ (Fig.~\ref{fig:majorSpecies}). Therefore, the NH$_3$-to-air ratio $r = Y_{\mathrm{NH}_3}/(Y_{\mathrm{O}_2}+Y_{\mathrm{N}_2})$ is kept at its nominal value, such that the NH$_3$ mass fraction hardly changes and the increase of $Z_\mathrm{H}$ is represented by H$_2$. This gives $Y_{\mathrm{NH}_3} = (Z_\mathrm{N} + Z_\mathrm{O})/(w_{\mathrm{N},\mathrm{NH}_3} + 1/r)$, from which $Y_{\mathrm{N}_2}$ and $Y_{\mathrm{H}_2}$ follow from Eq.~(\ref{eq:inletSpecies}). For FGM-$Z_j$, only the inlet composition follows from Eq.~(\ref{eq:stretchZ}), at a fixed inlet temperature. For FGM-$Z_j/h$ 2D, the inlet enthalpy follows from Eq.~(\ref{eq:stretchh}), such that the enthalpy is coupled to $Z_\mathrm{H}$ and cannot vary independently. For FGM-$Z_j{,}h$ 3D, additional flamelet sets are computed with inlet enthalpy offsets of $-40$ to $+55$~kJ/kg with respect to FGM-$Z_j/h$ 2D, covering the enthalpy range of the DC simulation, and $h$ is added as an independent control variable.

\begin{figure}[ht!]
\centering
\includegraphics[width=\columnwidth]{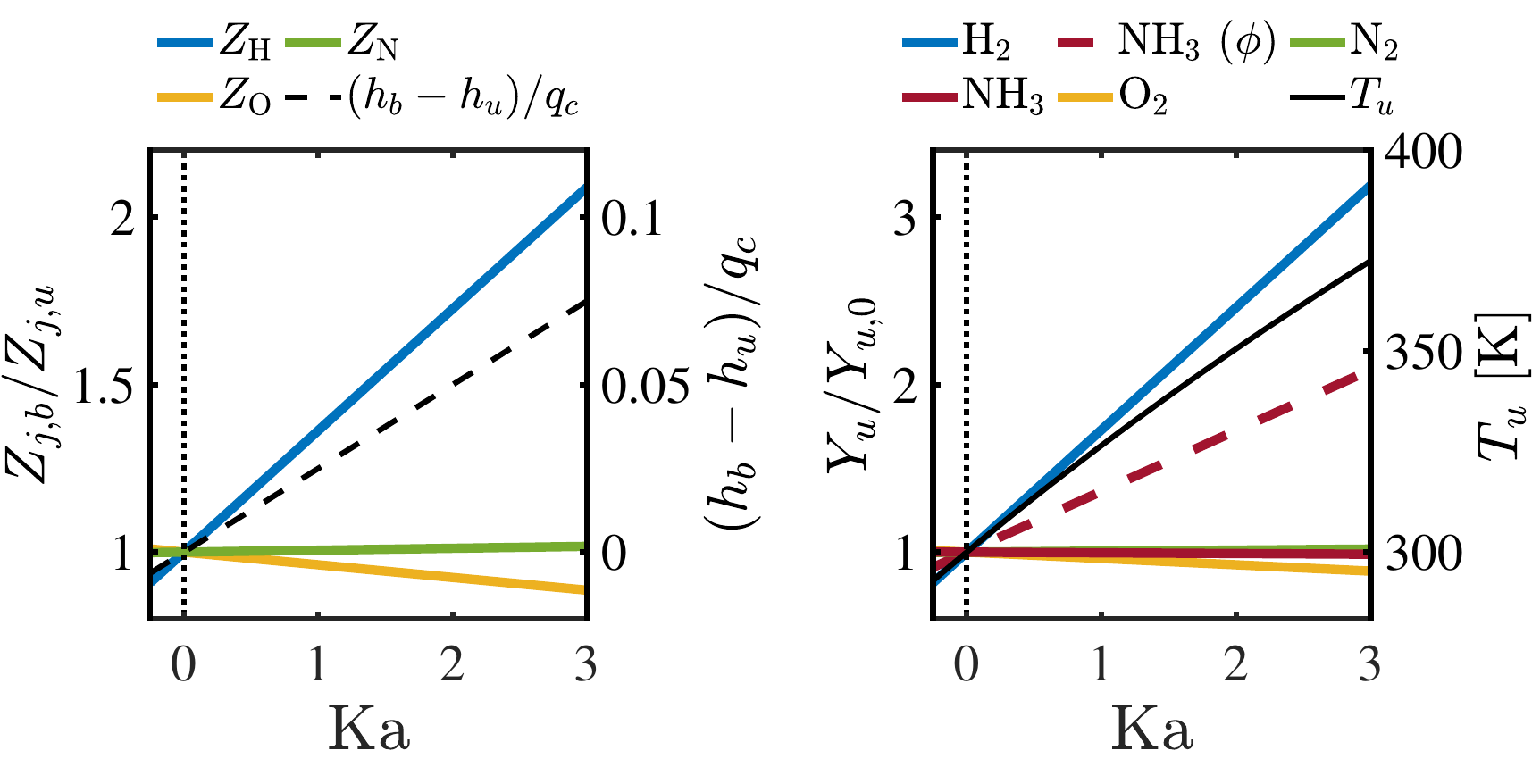}
\vspace{4pt}
\caption{Stretch-based inlet conditions versus $\mathrm{Ka}$. Left: theoretical burnt element mass fractions (left axis) and enthalpy change normalized by the heat of combustion $q_c$ (right axis) of a stretched flamelet, Eqs.~(\ref{eq:stretchZ}) and (\ref{eq:stretchh}). Right: resulting inlet mass fractions of the unstretched flamelets (left axis), and inlet temperature of FGM-$Z_j/h$ 2D (right axis). Red dashed: NH$_3$ for FGM-$\phi$.}
\label{fig:stretchedInlet}
\end{figure}

An overview of the four manifolds is given in Table~\ref{tab:manifolds}. For each manifold, transport equations, Eq.~(\ref{eq:cv}), are solved for all of its control variables. For the 2-D manifolds, the enthalpy is not transported, but retrieved from the manifold. The inlet conditions resulting from Eqs.~(\ref{eq:stretchZ})--(\ref{eq:inletSpecies}) are shown in Fig.~\ref{fig:stretchedInlet} as a function of $\mathrm{Ka}$. With increasing stretch, $Z_\mathrm{H}$ increases while $Z_\mathrm{O}$ decreases and $Z_\mathrm{N}$ remains nearly constant, such that mainly the inlet H$_2$ mass fraction increases, whereas in FGM-$\phi$ both fuel components increase in proportion to $Z_\mathrm{H}$ (Fig.~\ref{fig:stretchedInlet}, right). The stretch-based inlet temperature of FGM-$Z_j/h$ 2D increases by approximately 25~K per unit $\mathrm{Ka}$.

The four manifolds are chosen such that each manifold extends the previous one by a single ingredient, and the effect of each ingredient follows from the comparison of two consecutive manifolds. In the names, $Z_j$ denotes stretch-based inlet element mass fractions, $/h$ that the enthalpy is coupled to them, and $,h$ that the enthalpy is an independent control variable; 2D and 3D give the dimension of the manifold. FGM-$\phi$ and FGM-$Z_j$ differ only in how the inlet composition changes with $Z_\mathrm{H}$: in FGM-$\phi$, the H$_2$-to-NH$_3$ ratio is fixed, whereas in FGM-$Z_j$ it follows from the stretch-based element mass fractions. Their comparison shows whether this change of the elemental composition has to be represented. FGM-$Z_j$ and FGM-$Z_j/h$ 2D differ only in the inlet enthalpy, which shows the effect of the enthalpy change caused by preferential diffusion, under the assumption that it is coupled to the element mass fractions as in a 1-D stretched flame. FGM-$Z_j/h$ 2D and FGM-$Z_j{,}h$ 3D contain the same flamelets along this coupled path, but in FGM-$Z_j{,}h$ 3D the enthalpy can also deviate from it. Their comparison shows whether the enthalpy in a multi-dimensional flame behaves as in 1-D stretched flames, or has to be an independent control variable.

\begin{table}[ht!]
\footnotesize
\centering
\setlength{\tabcolsep}{3.5pt}
\caption{Manifolds considered in this work. All manifolds consist of unstretched flamelets; only their inlet composition $Y_{i,u}$ and enthalpy $h_u$ differ. The inlet conditions of the stretched-inlet manifolds are generated for $-0.2 \leq \mathrm{Ka} \leq 3$.}
\label{tab:manifolds}
\begin{tabular}{@{}llll@{}}
\toprule
Manifold & $Y_{i,u}$ & $h_u$ & Control var. \\ \midrule
FGM-$\phi$ & $\phi$ varied & $T_u = 300$~K & $\mathcal{Y}$, $Z_\mathrm{H}$ \\
FGM-$Z_j$ & Eq.~(\ref{eq:stretchZ}) & $T_u = 300$~K & $\mathcal{Y}$, $Z_\mathrm{H}$ \\
FGM-$Z_j/h$ 2D & Eq.~(\ref{eq:stretchZ}) & Eq.~(\ref{eq:stretchh}) & $\mathcal{Y}$, $Z_\mathrm{H}$ \\
FGM-$Z_j{,}h$ 3D & Eq.~(\ref{eq:stretchZ}) & $T_u$ varied & $\mathcal{Y}$, $Z_\mathrm{H}$, $h$ \\ \bottomrule
\end{tabular}
\end{table}

\section{Results\label{sec:results}}

All simulations in this work, i.e., the 1-D stretched flames and the 2-D TD unstable flames in the linear and non-linear regime, consider a lean ammonia--hydrogen--air mixture with $\phi = 0.4$ and $X_{\mathrm{H_2}} = 0.6$ in the fuel at $T_u = 300$~K and atmospheric pressure. The chemical mechanism of Stagni et al.~\cite{Stagni2020Ammonia} is used, with mixture-averaged and thermal (Soret) diffusion. The one-dimensional flames are computed with Chem1D \cite{Somers1994Chem1D}, and the multi-dimensional flames with the in-house OpenFOAM-based DC and FGM solvers \cite{Schepers2025FGMFlames}. The laminar burning velocity, thermal flame thickness and flame time of the unstretched flame are $s_L = 4.57$~cm/s, $l_F = 2.02$~mm and $\tau_F = 44.1$~ms.

\subsection{One-dimensional stretched flames\label{subsec:markstein}}

The response of the models to stretch is first assessed in one-dimensional stretched flames. Freely propagating flames are computed with Chem1D, in which a constant stretch rate $K$ is imposed in a window that extends from $4\,l_F$ upstream to $2.5\,l_F$ downstream of a fixed point at $T = 1140$~K, such that it contains both the preheat and reaction zone. The Karlovitz number is varied from $\mathrm{Ka} = -0.3$ to $0.4$ in steps of $0.025$, with additional points at $|\mathrm{Ka}| = 0.005$, $0.01$ and $0.015$. The FGM simulations of the 1-D flames are also performed with Chem1D, in which the control variable equations, Eq.~(\ref{eq:cv}), are implemented with the same manifolds and preferential diffusion terms as in the OpenFOAM solver. The response is quantified by the mass consumption rate
\begin{equation}
\label{eq:mc}
m_c = \frac{1}{\left(\mathcal{Y}_b - \mathcal{Y}_u\right)_0}\int_{x_u}^{x_b} \dot{\omega}_{\mathcal{Y}}\, \mathrm{d}x\;,
\end{equation}
with $x_u$ and $x_b$ the inlet and outlet of the domain, and $\left(\mathcal{Y}_b - \mathcal{Y}_u\right)_0$ the progress variable increase of the reference flamelet. The consumption-based Markstein number is defined as the negative slope of the normalized mass consumption rate at zero stretch, $\mathrm{Ma}_c = -\mathrm{d}(m_c/m_{c,0})/\mathrm{d}\mathrm{Ka}|_{\mathrm{Ka}=0}$, and is obtained from a quadratic polynomial fitted through the data points with $|\mathrm{Ka}| \leq 0.025$. Note that $\mathrm{Ma}_c$ differs from the conventional definition based on the displacement speed: $m_c$ only changes with stretch through preferential diffusion effects, and therefore $\mathrm{Ma}_c = 0$ for unity Lewis numbers.

\begin{figure}[t!]
\centering
\includegraphics[width=\columnwidth]{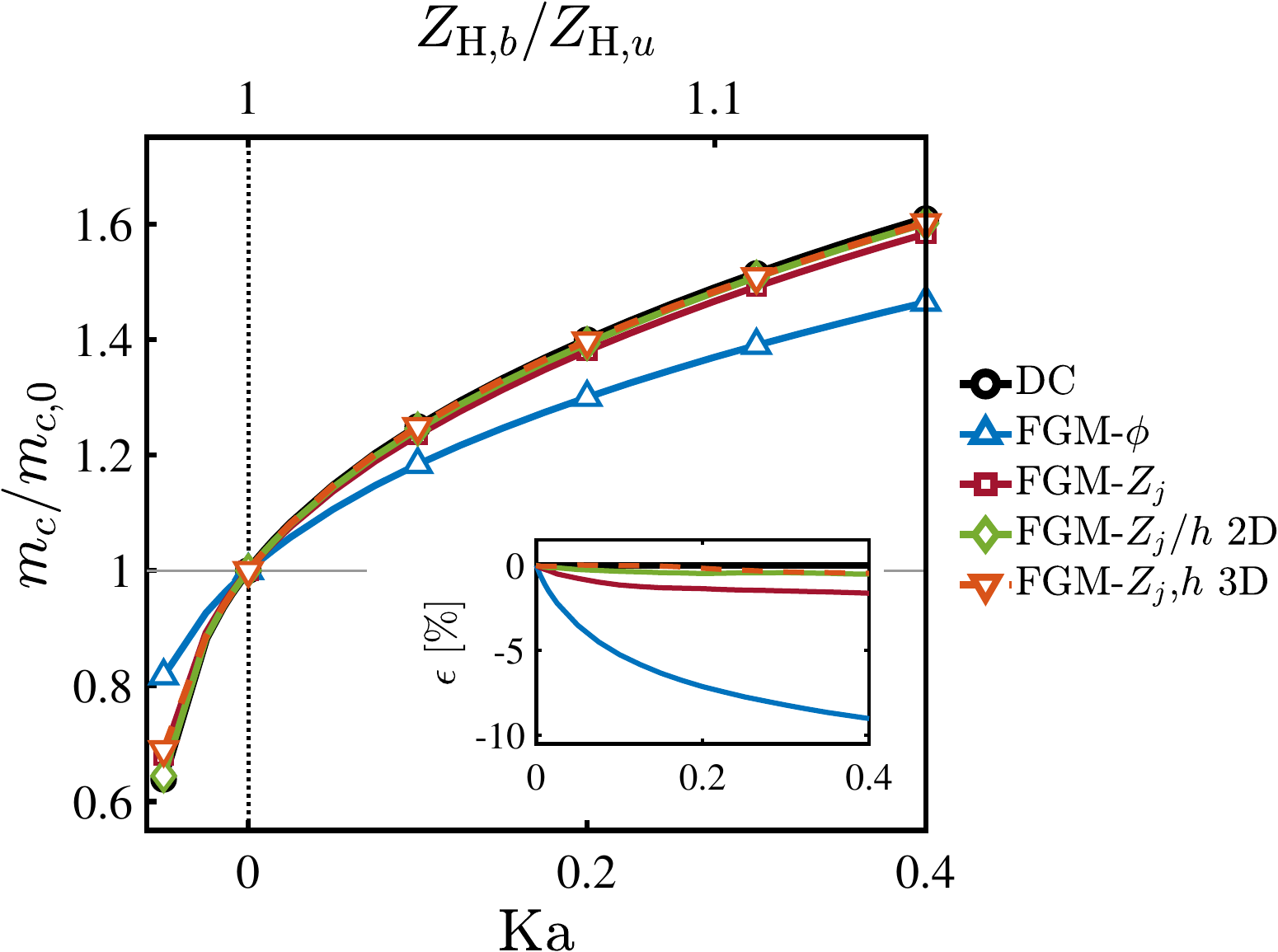}
\vspace{4pt}
\caption{Normalized mass consumption rate of 1-D stretched flames versus $\mathrm{Ka}$; top axis: theoretical burnt hydrogen element mass fraction, Eq.~(\ref{eq:stretchZ}); inset: deviation from DC, $\epsilon = (m_c - m_{c,\mathrm{DC}})/m_{c,\mathrm{DC}}$.}
\label{fig:mc}
\end{figure}

\begin{table}[t!]
\footnotesize
\centering
\setlength{\tabcolsep}{3.5pt}
\caption{Consumption-based Markstein number of 1-D stretched flames and its deviation from DC.}
\label{tab:markstein}
\begin{tabular}{@{}lccccc@{}}
\toprule
 & DC & FGM-$\phi$ & FGM-$Z_j$ & FGM-$Z_j/h$ & FGM-$Z_j{,}h$ \\
 & & & & 2D & 3D \\ \midrule
$\mathrm{Ma}_c$ & $-3.92$ & $-2.60$ & $-3.65$ & $-3.89$ & $-3.87$ \\
$\epsilon_{\mathrm{Ma}_c}$ & -- & $34\%$ & $7\%$ & $0.8\%$ & $1.3\%$ \\ \bottomrule
\end{tabular}
\end{table}

\begin{figure}[t!]
\centering
\includegraphics[width=\columnwidth]{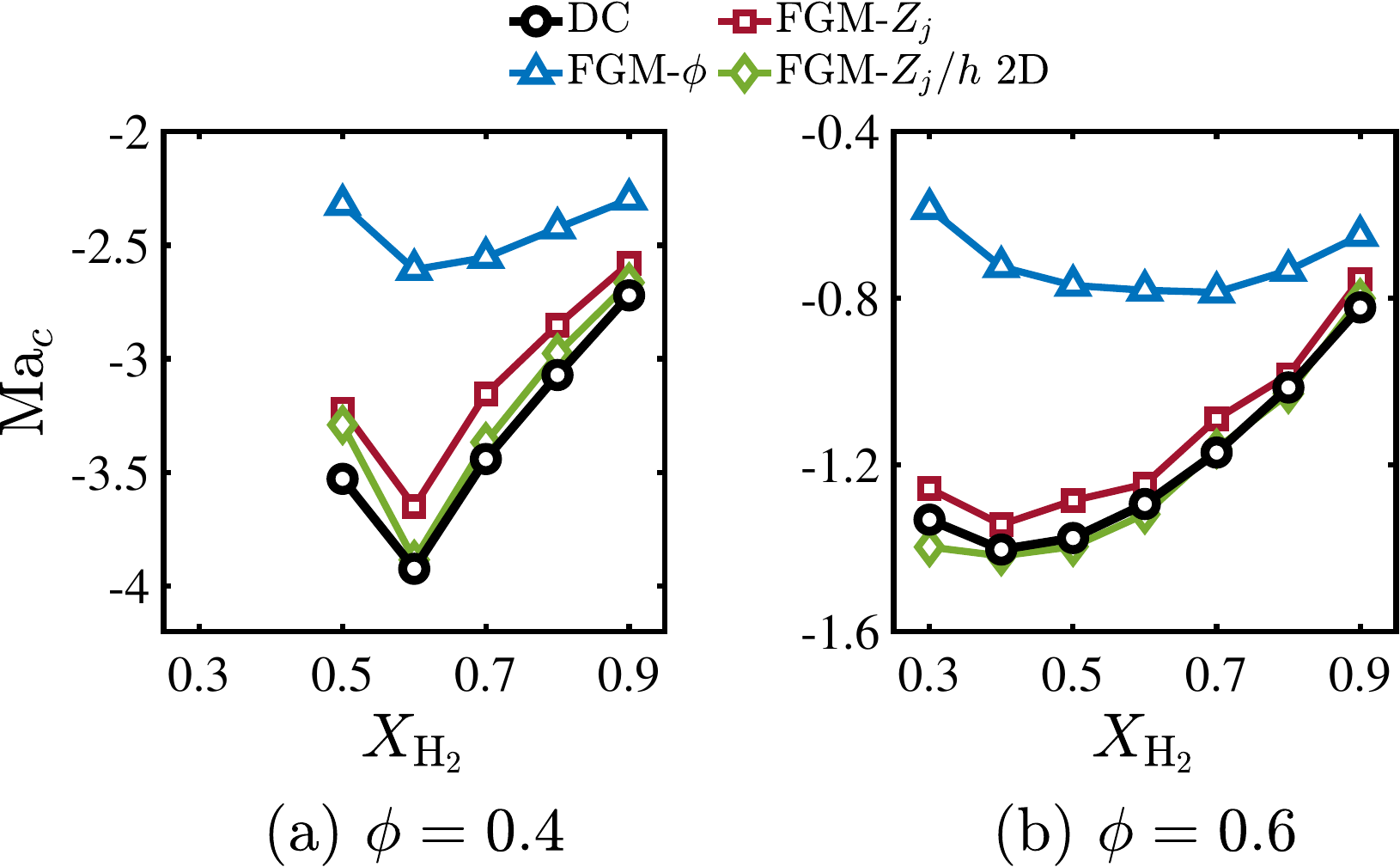}
\vspace{4pt}
\caption{Consumption-based Markstein number of 1-D stretched flames versus the hydrogen mole fraction in the fuel, $X_{\mathrm{H_2}}$, for (a) $\phi = 0.4$ and (b) $\phi = 0.6$.}
\label{fig:maGrid}
\end{figure}

The predicted mass consumption rates are shown in Fig.~\ref{fig:mc}, and the Markstein numbers are listed in Table~\ref{tab:markstein}. The DC flame has a large negative Markstein number, $\mathrm{Ma}_c = -3.92$, which is characteristic of a TD unstable mixture. FGM-$\phi$ significantly underpredicts the response to stretch ($\mathrm{Ma}_c = -2.60$), and the mass consumption rate deviates by $9\%$ at $\mathrm{Ka} = 0.4$. In this manifold, the increase of $Z_\mathrm{H}$ under positive stretch is accompanied by an equally strong increase of NH$_3$ (Fig.~\ref{fig:stretchedInlet}), whereas in DC the ratio between the hydrogen and nitrogen element mass fractions increases, since H$_2$ diffuses much faster than NH$_3$. FGM-$Z_j$, in which the element mass fractions vary consistently with the Lewis numbers of the fuel components, reduces the error in the predicted Markstein number from $34\%$ to $7\%$ ($\mathrm{Ma}_c = -3.65$). Including the stretch-based inlet enthalpy, FGM-$Z_j/h$ 2D recovers the DC Markstein number within $1\%$ ($\mathrm{Ma}_c = -3.89$), and the mass consumption rate within $0.5\%$ over the full range of $\mathrm{Ka}$. The 3-D manifold gives nearly the same result ($\mathrm{Ma}_c = -3.87$), which is expected, since FGM-$Z_j/h$ 2D is embedded in the 3-D manifold, and in a 1-D stretched flame the transported enthalpy follows the coupled relation with $Z_\mathrm{H}$. The additional enthalpy dimension can therefore only be beneficial in multi-dimensional flames, where the enthalpy is not uniquely related to $Z_\mathrm{H}$.

To assess whether these conclusions also hold for other mixtures, the Markstein numbers are computed for $\phi = 0.4$ and $0.6$ and hydrogen fractions $X_{\mathrm{H_2}} = 0.3$ to $0.9$ in the fuel, shown in Fig.~\ref{fig:maGrid}. For $\phi = 0.4$, no steady solutions could be obtained for $X_{\mathrm{H_2}} < 0.5$. Since the 3-D manifold gives the same results as FGM-$Z_j/h$ 2D in 1-D flames, it is not considered here, and the additional enthalpy dimension is only assessed in the multi-dimensional flames of Sections~\ref{subsec:linear} and~\ref{subsec:nonlinear}. The DC Markstein number is negative for all mixtures, and decreases strongly with decreasing equivalence ratio. For both values of the equivalence ratio, the most negative Markstein number is found at an intermediate hydrogen fraction, $X_{\mathrm{H_2}} = 0.6$ for $\phi = 0.4$ and $X_{\mathrm{H_2}} = 0.4$ for $\phi = 0.6$, which agrees with the non-monotonic dependence of the TD instability \cite{Lehmann2025LSA} and of the measured Markstein length \cite{Zitouni2023InfluenceLength} on the hydrogen fraction. FGM-$\phi$ significantly underpredicts the response to stretch for all mixtures, with mean deviations of $26\%$ and $39\%$ for $\phi = 0.4$ and $0.6$, respectively. The deviation decreases with increasing hydrogen fraction, since the blend then approaches pure hydrogen, for which an equivalence ratio variation represents the change of the elemental composition very well. FGM-$Z_j$ reduces the mean deviation to $7.3\%$ and $5.5\%$, and captures the trends with both $\phi$ and $X_{\mathrm{H_2}}$. Including the stretch-based inlet enthalpy further reduces the mean deviation to $3.0\%$ and $2.0\%$ for $\phi = 0.4$ and $0.6$, respectively. The enthalpy correction is thus most beneficial for the very lean mixtures with large negative Markstein numbers, which are of interest for TD unstable flames, and the TD unstable flame studied in the remainder of this work is representative of these mixtures.

\subsection{Linear regime\label{subsec:linear}}

\begin{figure}[t!]
\centering
\includegraphics[width=0.82\columnwidth]{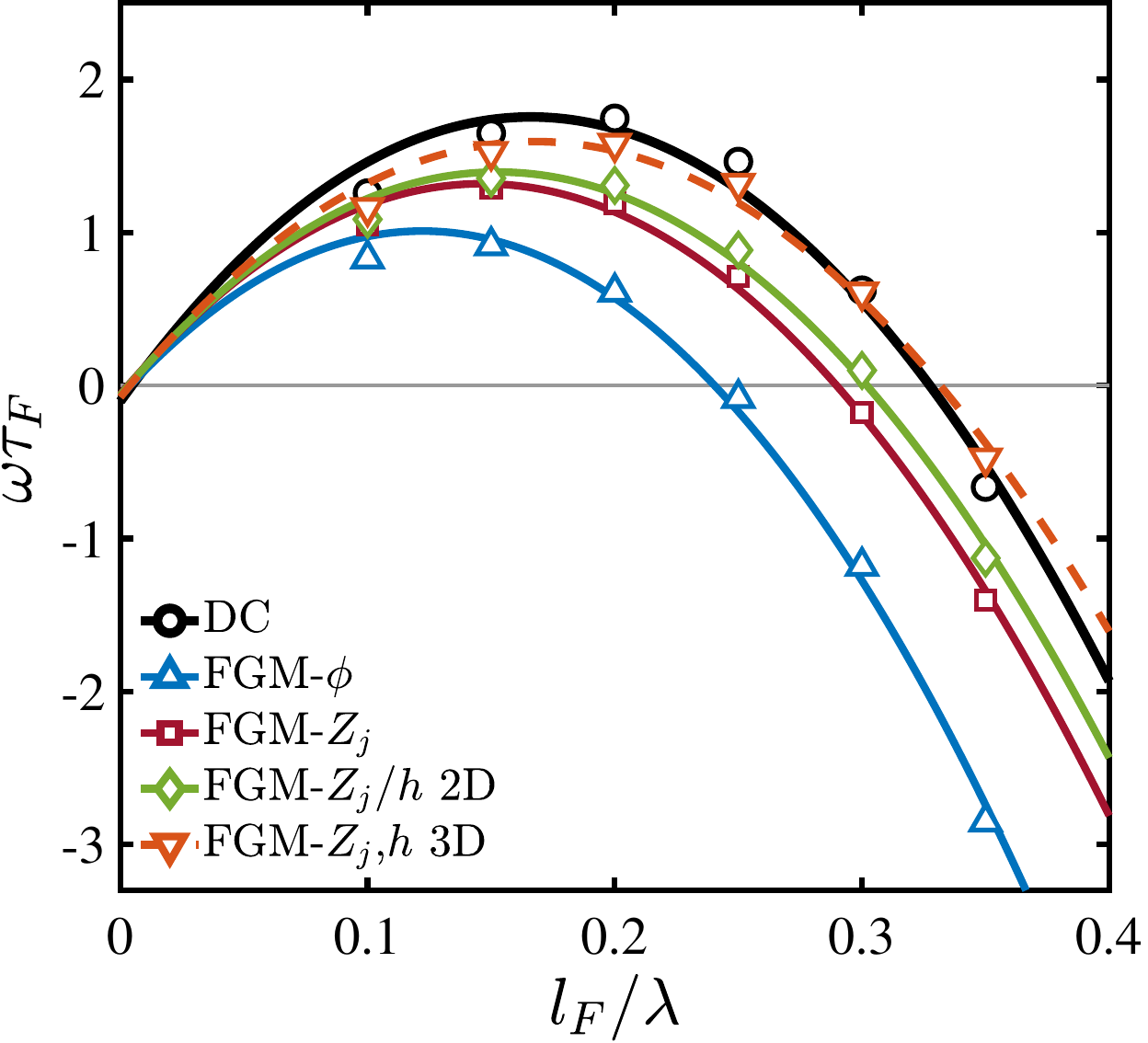}
\vspace{4pt}
\caption{Dispersion relation of the planar flame; symbols: computed growth rates, lines: quadratic fits through the origin.}
\label{fig:lsa}
\end{figure}

TD unstable flames in the linear regime are analyzed by computing the growth rate of small sinusoidal perturbations of a planar flame of the reference mixture ($\phi = 0.4$, $X_{\mathrm{H_2}} = 0.6$), similar to \cite{Schepers2025FGMFlames}. The reference flamelet is mapped onto a 2-D domain with a lateral width of one wavelength $\lambda$ and periodic lateral boundaries, which extends from $20\,l_F$ upstream to $30\,l_F$ downstream of the flame front. The front is perturbed by $x_f = A_0 \sin(2\pi y/\lambda)$ with $A_0 = 0.04\,l_F$. The mesh is uniform with a cell size of $l_F/100$ within $3\,l_F$ of the front, as in~\cite{Schepers2025FGMFlames}, and the inlet velocity equals $s_L$. The growth rate $\omega$ follows from an exponential fit of the amplitude $A(t)$ of this perturbation in the propagation direction over the second half of the simulation, and is computed for $l_F/\lambda = 0.10$ to $0.35$. The dispersion relation $\omega\tau_F(l_F/\lambda)$ is fitted with a quadratic polynomial through the origin.

The dispersion relations are shown in Fig.~\ref{fig:lsa}, and the maximum growth rate $\omega_{\max}$ and the cut-off wavenumber $l_F/\lambda_c$, above which perturbations decay ($\omega < 0$), are listed in Table~\ref{tab:unstable}. The DC flame has its maximum growth rate at $l_F/\lambda = 0.17$. All FGM models underpredict the growth rates, but the accuracy increases with a better description of the preferential diffusion effects in the manifold. FGM-$\phi$ strongly underpredicts both $\omega_{\max}$ and the cut-off wavenumber, which is consistent with its underpredicted Markstein number, and FGM-$Z_j$ and FGM-$Z_j/h$ 2D significantly reduce this deviation. Remarkably, the difference between FGM-$Z_j/h$ 2D and the 3-D manifold is much larger in the linear regime than in the one-dimensional flames: the 3-D manifold is much closer to DC in $\omega_{\max}$ and recovers the cut-off wavenumber almost exactly. In the curved front of a perturbed flame, the enthalpy is redistributed along the flame front by the preferential diffusion of heat and species, and is therefore no longer uniquely related to $Z_\mathrm{H}$. Only the 3-D manifold, in which enthalpy is an independent control variable, can represent these states.

The computational cost of the models is compared using these simulations, since for each wavelength all models use the same mesh, time step and number of time steps. In terms of core-hours, the FGM simulations are $50$ to $70$ times cheaper than DC, with a cost of $6.5$ to $8$ core-$\mu$s per cell and time step compared to $435$ to $485$ core-$\mu$s for DC. The cost of the four manifolds differs by less than $10\%$, and the 3-D manifold is only a few percent more expensive than the 2-D manifolds, although its table is about $13$ times larger. Hence, the additional dimension improves the accuracy at a negligible increase of the computational time, although the table requires about $13$ times more memory.

\subsection{Non-linear regime\label{subsec:nonlinear}}

\begin{figure*}[t!]
\centering
\includegraphics[width=\textwidth]{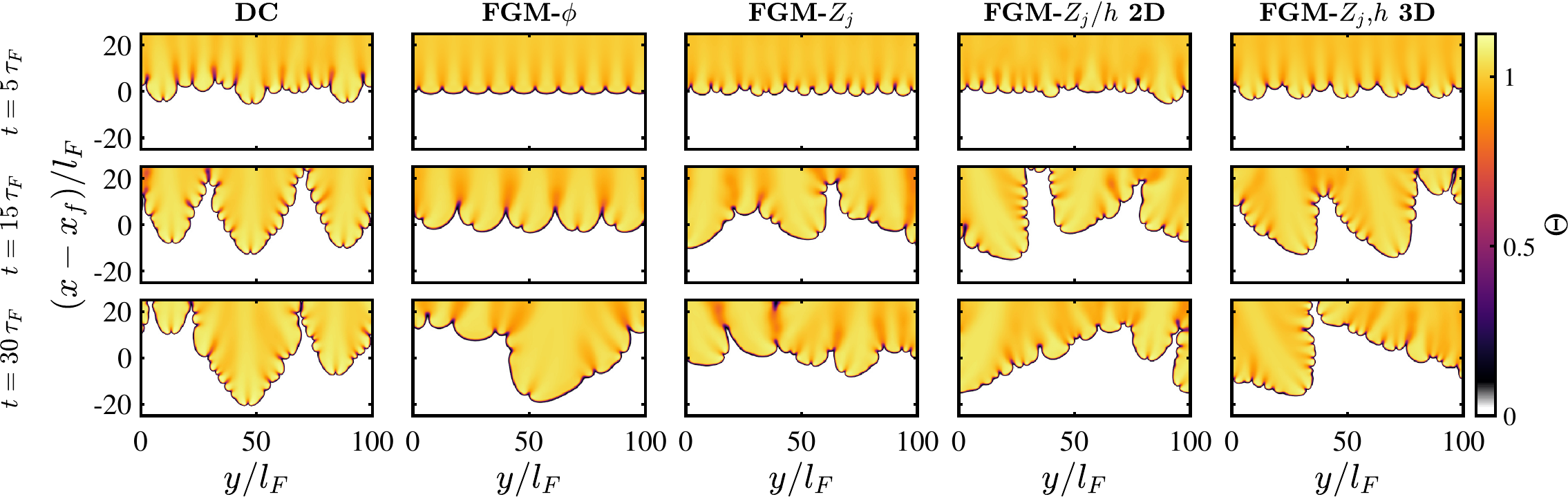}
\vspace{4pt}
\caption{Normalized temperature $\Theta = (T - T_u)/(T_{ad} - T_u)$ of the planar flame at $t = 5$, $15$ and $30\,\tau_F$, in a frame attached to the mean flame position $x_f$.}
\label{fig:snapshots}
\end{figure*}

\begin{figure}[t!]
\centering
\includegraphics[width=\columnwidth]{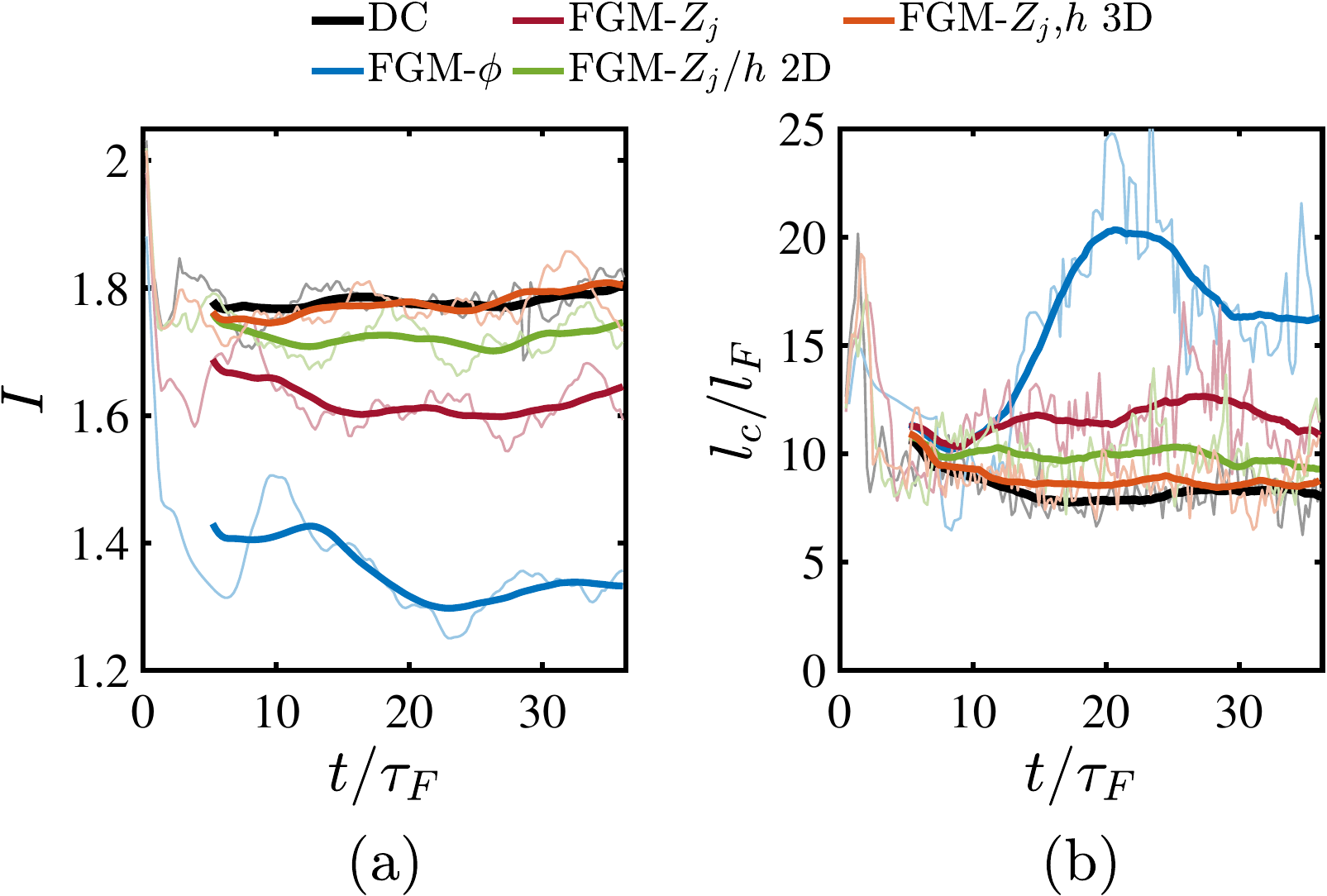}
\vspace{4pt}
\caption{(a) Consumption per unit flame length $I = s_c W/(s_L L)$ and (b) cell size $l_c = L/N$ versus time. Thin lines: instantaneous values; thick lines: moving average over $10\,\tau_F$.}
\label{fig:growth}
\end{figure}

\begin{figure*}[t!]
\centering
\includegraphics[width=\textwidth]{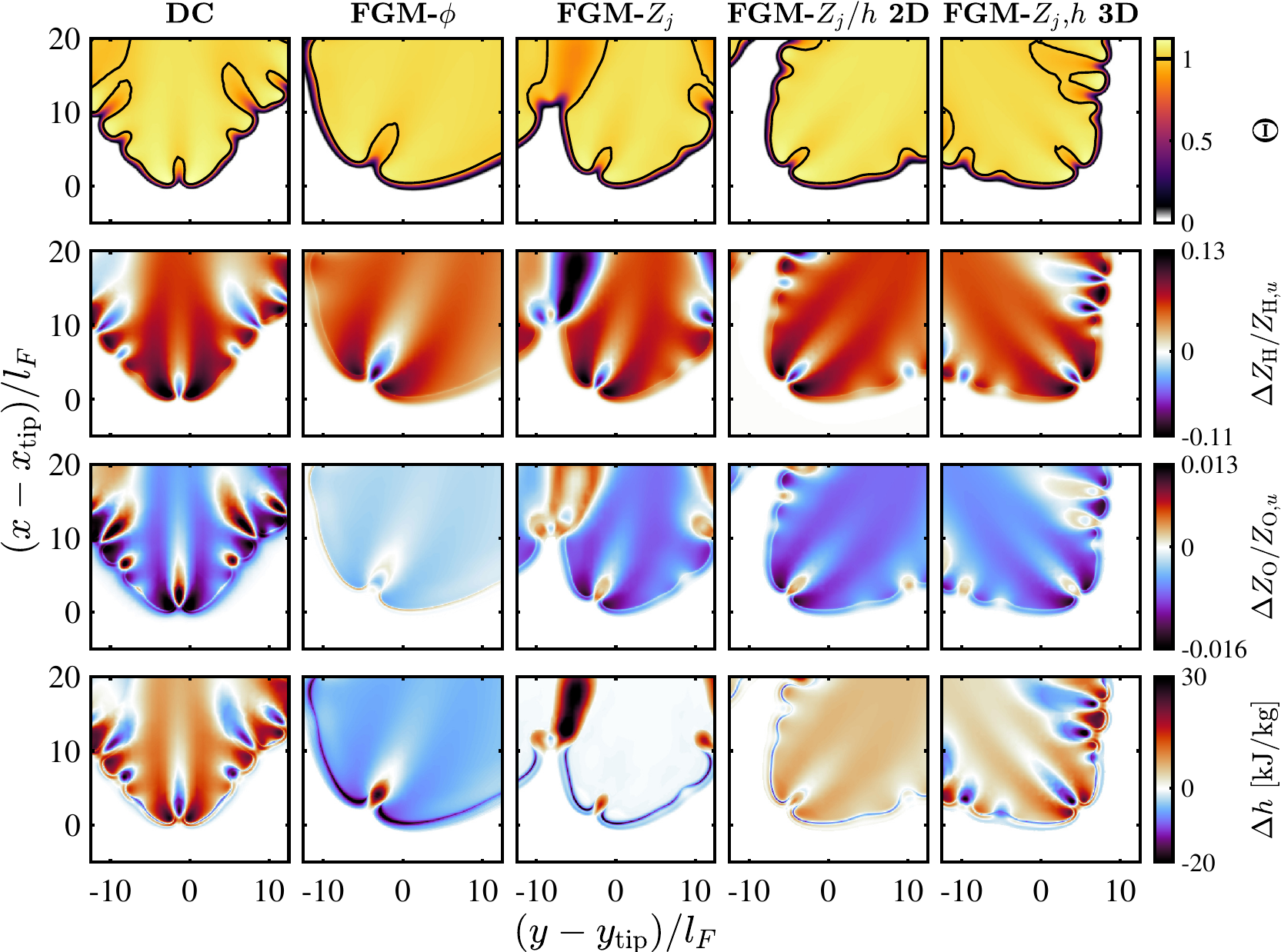}
\vspace{4pt}
\caption{Leading cell at $t = 30\,\tau_F$. From top to bottom: normalized temperature $\Theta$ with the $\Theta = 1$ iso-line, and the deviations $\Delta Z_\mathrm{H}$, $\Delta Z_\mathrm{O}$ and $\Delta h$ from the reference flamelet at the local progress variable, with $\Delta Z_j$ normalized by the unburnt value $Z_{j,u}$.}
\label{fig:cusp}
\end{figure*}

The non-linear evolution is studied in a 2-D domain of $200\,l_F \times 100\,l_F$ with periodic lateral boundaries. The lateral width of $100\,l_F$ contains approximately $17$ wavelengths of maximum growth and $12$ cells of the DC flame, and a width of $100\,l_F$ was found sufficient to obtain a domain-independent consumption speed of lean hydrogen flames~\cite{Berger2019CharacteristicFlames,Berger2022Part2}. As initial condition, the flamelet solution is mapped onto the domain with the front at $x = 100\,l_F$, perturbed by ten sinusoidal waves with an amplitude of $0.75\,l_F$. The inlet velocity is $0.12$~m/s, such that the cellular flames remain inside the domain. Adaptive mesh refinement based on the temperature gradient and heat release rate gives a cell size of $l_F/20$ in the flame front, a resolution for which further refinement did not affect the flame dynamics of TD unstable hydrogen flames~\cite{Schepers2025FGMFlames}. The simulations are run for approximately $45\,\tau_F$, and are evaluated up to $t = 36\,\tau_F$, when the leading finger of the DC flame approaches the inlet. This is long enough for the consumption per unit flame length to become approximately statistically steady, whereas the cell size still increases slowly due to cell merging (Fig.~\ref{fig:growth}); all models are therefore compared over the same time window.

The normalized temperature $\Theta = (T - T_u)/(T_{ad} - T_u)$, with $T_{ad}$ the adiabatic equilibrium temperature of the reference mixture, is shown at $t = 5$, $15$ and $30\,\tau_F$ in Fig.~\ref{fig:snapshots}, in a frame attached to the mean flame position $x_f$. In all cases, the imposed perturbation saturates within a few $\tau_F$, after which the cells grow, split and merge. The DC flame shows large cells covered with small cusps already at $t = 5\,\tau_F$, which develop into deep fingers with small cells on their flanks. FGM-$\phi$ develops much slower, and its structures are much larger: at $t = 5\,\tau_F$ the front is still nearly planar with only shallow undulations, and at $t = 30\,\tau_F$ it consists of a single large finger with a smooth leading edge and only a few shallow cusps. This is in line with the dispersion relation in Fig.~\ref{fig:lsa}, in which FGM-$\phi$ has a much lower growth rate and its unstable range is shifted towards longer wavelengths. The stretched-inlet manifolds are much closer to DC: FGM-$Z_j$ and FGM-$Z_j/h$ 2D show the same structure of fingers covered with small cells, and the 3-D manifold most closely resembles the DC flame, consistent with the growth rate and range of unstable wavelengths, which increase from FGM-$\phi$ to the 3-D manifold (Fig.~\ref{fig:lsa}). However, as the fronts evolve chaotically, the differences between DC and the stretched-inlet manifolds are difficult to assess by eye from instantaneous snapshots, and they are therefore quantified in the following.

\begin{table}[t!]
\footnotesize
\centering
\setlength{\tabcolsep}{2.6pt}
\caption{Results of DC and the FGM models for the TD unstable flame. Linear regime: maximum growth rate $\omega_{\max}\tau_F$ and cut-off wavenumber $l_F/\lambda_c$; non-linear regime: consumption per unit flame length $I$ and cell size $l_c/l_F$, averaged over $26 \leq t/\tau_F \leq 36$.}
\label{tab:unstable}
\begin{tabular}{@{}lccccc@{}}
\toprule
 & DC & FGM-$\phi$ & FGM-$Z_j$ & FGM-$Z_j/h$ & FGM-$Z_j{,}h$ \\
 & & & & 2D & 3D \\ \midrule
$\omega_{\max}\tau_F$ & $1.76$ & $1.01$ & $1.32$ & $1.40$ & $1.59$ \\
$l_F/\lambda_c$ & $0.327$ & $0.240$ & $0.290$ & $0.302$ & $0.332$ \\
\midrule
$I$ & $1.79$ & $1.34$ & $1.61$ & $1.73$ & $1.79$ \\
$l_c/l_F$ & $8.3$ & $16.4$ & $11.9$ & $9.7$ & $8.7$ \\ \bottomrule
\end{tabular}
\end{table}

To quantify these observations, the consumption speed $s_c = U_{in} - \mathrm{d}x_f/\mathrm{d}t$ is computed, with $x_f$ the area with $T < 800$~K divided by the lateral domain width $W$. Following~\cite{Berger2022Part2}, $s_c$ is decomposed into the wrinkling factor $\Sigma = L/W$, with $L$ the length of the $T = 800$~K iso-line, and the consumption per unit flame length $I$, also referred to as the stretch factor, such that $s_c/s_L = I\,\Sigma$. Here, $I = 1$ for an unstretched planar flame, and $I > 1$ indicates that the burning rate, averaged along the flame front, is enhanced by preferential diffusion.

In addition, a characteristic cell size is determined from the cusps of the front, i.e., the sharp troughs between two cells that point towards the burnt gas. The $T = 800$~K iso-line is resampled with a uniform spacing of $0.05\,l_F$ and smoothed with a Gaussian filter of width $0.25\,l_F$ to remove grid-scale oscillations, after which its curvature $\kappa$ is computed, defined positive when the front is convex towards the unburnt gas. Since the cusps appear as distinct negative peaks of $\kappa$~\cite{Berger2022Part2}, a cusp is identified as a local minimum of the curvature with $\kappa\,l_F < -1$, at least $l_F$ apart from the neighbouring cusp along the front. The cell size $l_c = L/N$, with $N$ the number of cusps, is then the mean arc length of the front between two cusps. Both $I$ and $l_c$ are shown in Fig.~\ref{fig:growth}.

The values of $I$ and $l_c$, averaged over the last $10\,\tau_F$, are listed in Table~\ref{tab:unstable}. For DC, the burning rate per unit flame length is enhanced by almost $80\%$ compared to the unstretched flame. FGM-$\phi$ significantly underpredicts $I$, the stretched-inlet manifolds strongly reduce this deviation, and the 3-D manifold is very close to DC. The global consumption speed $s_c$ is not used to compare the models, as it is dominated by the flame length, which depends on the realisation of the cell dynamics. When cells split or merge, or when a deep finger forms, the flame length changes strongly, and the moment at which this happens is sensitive to small differences in the initial conditions. This is illustrated by three FGM-$Z_j/h$ 2D simulations with small differences in the initial perturbation and numerical settings: their values of $s_c$ differ by up to $38\%$, while $I$ differs by less than $1.5\%$. Hence, $I$ is a robust measure of the local burning rate, whereas differences in $s_c$ between single realisations of different models cannot be attributed to the manifold.

The cell size in Fig.~\ref{fig:growth}b shows the same trend as $I$. DC has the smallest cells, whereas FGM-$\phi$ has the largest cells, after a temporary maximum around $t = 20\,\tau_F$ as its cells merge into a single large cell. The stretched-inlet manifolds approach the DC cell size, and the 3-D manifold is very close to it. The ordering of $l_c$ thus follows the Markstein number and the maximum growth rate in Figs.~\ref{fig:mc} and~\ref{fig:lsa}: a stronger response to stretch results in a faster growth of small perturbations and a finer cellular structure in the non-linear regime. Assuming semicircular cells, Berger et al.~\cite{Berger2022Part2} converted the arc length between two cusps into a cell size $\lambda_{cell} = 2l_c/\pi$. For the DC flame, this gives $\lambda_{cell} = 5.3\,l_F$, which is close to the wavelength of maximum growth $\lambda_{\omega_{\max}} = l_F/0.17 = 5.9\,l_F$ in Fig.~\ref{fig:lsa}. This agrees with TD unstable hydrogen flames, for which $\lambda_{cell} = 5$--$9\,l_F$ and $\lambda_{\omega_{\max}} = 4.5$--$5.6\,l_F$ were found~\cite{Berger2022Part2}, and shows that the size of the small cells in the non-linear regime is set by the linear instability.

\begin{figure*}[t!]
\centering
\includegraphics[width=\textwidth]{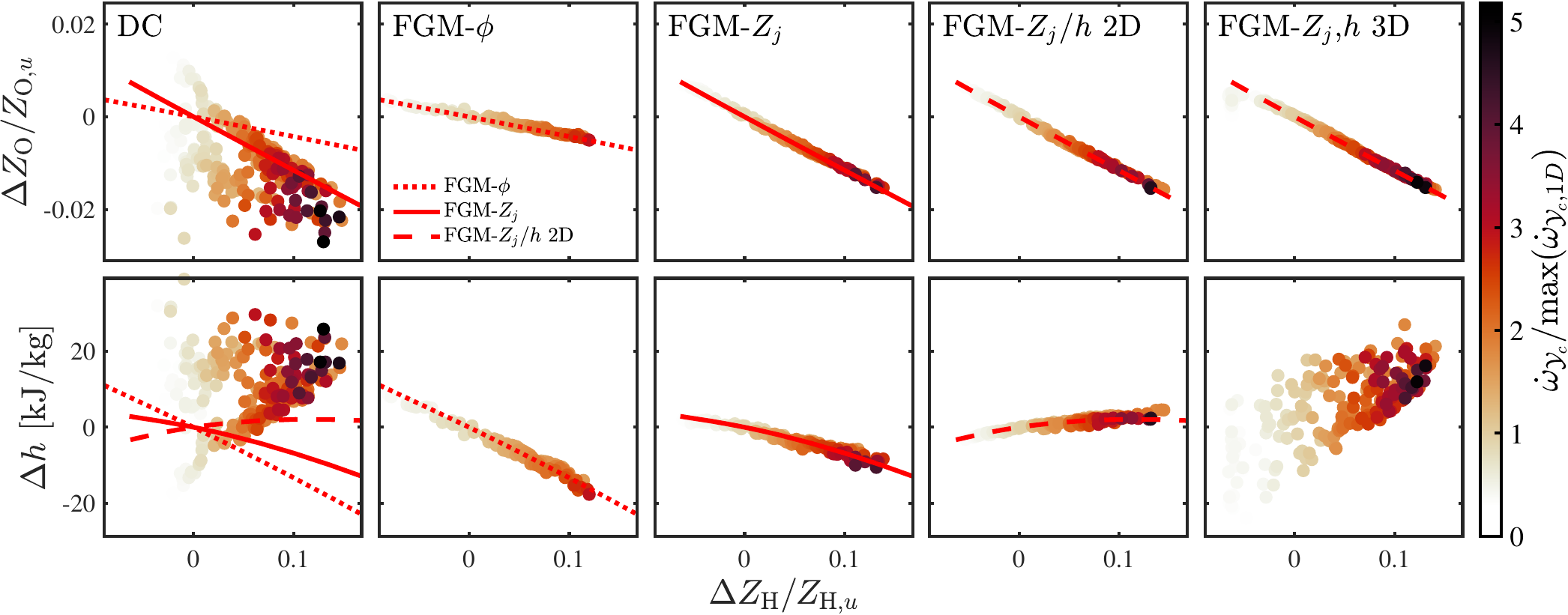}
\vspace{4pt}
\caption{Deviation of $Z_\mathrm{O}$ (top) and $h$ (bottom) from the reference flamelet versus that of $Z_\mathrm{H}$ (normalized as in Fig.~\ref{fig:cusp}) at $t = 30\,\tau_F$, at equal normalized progress variable, for the reaction zone $0.90 \le C \le 0.97$, coloured by the progress variable source term. Lines: states contained in the manifolds, i.e., the flamelets of FGM-$Z_j$ (solid), FGM-$Z_j/h$ 2D (dashed) and FGM-$\phi$ (dotted) evaluated at $C = 0.94$, where the source term of the reference flamelet is maximum. Each panel shows the lines of its own manifold, the DC panels those of all manifolds; the 3-D manifold has no line for $h$, since $h$ is an independent control variable.}
\label{fig:scatter}
\end{figure*}

To further analyse the differences between the models, the thermo-chemical state in the leading cell at $t = 30\,\tau_F$ is shown in Fig.~\ref{fig:cusp}, as the deviation of $Z_\mathrm{H}$, $Z_\mathrm{O}$ and $h$ from the reference flamelet at the same progress variable, $\Delta Z_j = Z_j - Z_j^{\mathrm{ref}}(\mathcal{Y})$ and $\Delta h = h - h^{\mathrm{ref}}(\mathcal{Y})$. In the DC simulation, the hydrogen element mass fraction increases by up to $13\%$ in the positively curved leading cell due to the focusing of H$_2$, while it decreases in the negatively curved cusps, as reported for turbulent ammonia--hydrogen flames~\cite{Gaucherand2024DNSEffects}. This variation of $Z_\mathrm{H}$ is captured by all FGM models with a similar magnitude, since $Z_\mathrm{H}$ is transported with the preferential diffusion term of Eq.~(\ref{eq:Jcv}), which thus represents the preferential diffusion of hydrogen well. Simultaneously, $Z_\mathrm{O}$ decreases in the cell and the enthalpy increases by about $30$~kJ/kg, resulting in super-adiabatic temperatures as observed in lean hydrogen~\cite{Berger2022Part2,Berger2023FlameFlames,Howarth2023Thermodiffusively-unstablePoints,Schepers2025FGMFlames} and ammonia--hydrogen flames~\cite{Lehmann2025NO}. FGM-$\phi$ hardly predicts a decrease of $Z_\mathrm{O}$. In this manifold, the H$_2$-to-NH$_3$ ratio is fixed, such that all inlet compositions lie on the mixing line between the fuel blend and air, and $Z_\mathrm{O}$ only decreases through the dilution of the air by the added fuel. In the stretched-inlet manifolds, $Z_\mathrm{O}$ instead follows from Eq.~(\ref{eq:stretchZ}), which accounts for the preferential diffusion of all species and gives a considerably stronger decrease of $Z_\mathrm{O}$ with increasing $Z_\mathrm{H}$ (Fig.~\ref{fig:stretchedInlet}), as in DC. Hence, FGM-$Z_j$, FGM-$Z_j/h$ 2D and the 3-D manifold all capture the decrease of $Z_\mathrm{O}$ in the cell. The enthalpy improves gradually with each manifold: FGM-$\phi$ predicts a decrease of enthalpy in the cell, FGM-$Z_j$ hardly any change, and FGM-$Z_j/h$ 2D an increase, which is however smaller than in DC and nearly uniform over the cell. Only the 3-D manifold reproduces the magnitude and the alternation of enthalpy excess and deficit between the small cells and cusps. This shows that the enthalpy in the multi-dimensional flame is not coupled to $Z_\mathrm{H}$, and has to be represented as an independent control variable.

This is further analysed in Fig.~\ref{fig:scatter}, in which the deviations from the reference flamelet of all points in the reaction zone are shown against $\Delta Z_\mathrm{H}$, coloured by the progress variable source term. Here, the reference flamelet is subtracted at the same normalized progress variable $C = (\mathcal{Y} - \mathcal{Y}_u)/(\mathcal{Y}_b - \mathcal{Y}_u)$ of the corresponding manifold flamelet, rather than at the same $\mathcal{Y}$ as in Fig.~\ref{fig:cusp}, since the burnt value $\mathcal{Y}_b$ differs between the flamelets. The red lines show the states contained in each manifold. A manifold consists of a family of flamelets that differ only in their inlet conditions. Evaluating each flamelet at $C = 0.94$, where the source term of the reference flamelet is maximum, gives one point $(\Delta Z_\mathrm{H}, \Delta Z_\mathrm{O}, \Delta h)$ per flamelet, and connecting these points over the family gives the red line. The lines thus represent the manifold in the reaction zone, and therefore only the points in the same region, $0.90 \le C \le 0.97$, are shown. Since $Z_\mathrm{O}$ and $h$ are not transported in the 2-D manifolds but retrieved from them, all their states lie on these lines, which thus represent the relation between $Z_\mathrm{O}$, $h$ and $Z_\mathrm{H}$ that each manifold assumes.

In DC, both $Z_\mathrm{O}$ and $h$ show a considerable scatter around their mean variation with $Z_\mathrm{H}$, which none of the 2-D manifolds can capture. The difference between the two lies in the mean variation. For $Z_\mathrm{O}$, the DC scatter lies close to the FGM-$Z_j$ line, i.e., the stretch-based relation of Eq.~(\ref{eq:stretchZ}), albeit slightly below it at the highest $Z_\mathrm{H}$, such that the mean variation of $Z_\mathrm{O}$ is well approximated as a function of $Z_\mathrm{H}$ by the stretched-inlet manifolds. The FGM-$\phi$ line, in contrast, shows a too weak decrease of $Z_\mathrm{O}$ with increasing $Z_\mathrm{H}$. For the enthalpy, in contrast, the DC scatter lies well above the FGM-$Z_j/h$ 2D line, with values of $10$ to $25$~kJ/kg at the highest source terms, i.e., $0.8$ to $2\%$ of the heat of combustion $q_c = 1270$~kJ/kg, whereas eliminating $K$ from Eqs.~(\ref{eq:stretchZ}) and~(\ref{eq:stretchh}) gives only a small increase of $h$ with $Z_\mathrm{H}$. This relation is derived for 1-D stretched flames, in which the enthalpy and element variations both follow from the same flame stretch. In the curved cells of the multi-dimensional flame, this coupling holds approximately for the element mass fractions, but not for the enthalpy, not even on average. A possible reason is that Eqs.~(\ref{eq:stretchZ}) and~(\ref{eq:stretchh}) assume a steady, flat flame with a uniform stretch rate, in which all fluxes are normal to the front, whereas in the cells the stretch rate varies strongly along the front, and heat and species can be redistributed between the cells and cusps by tangential diffusion. Only the 3-D manifold, in which $h$ is an independent control variable, reproduces the enthalpy and the corresponding source term of DC. This explains why FGM-$Z_j/h$ 2D recovers the Markstein number of the 1-D flames, while only the 3-D manifold accurately captures the dispersion relation and the burning rate in the non-linear regime.

\section{Conclusions\label{sec:conclusions}}
FGM is applied to TD unstable ammonia--hydrogen--air flames, and four manifolds are compared to DC in 1-D stretched flames and in simulations of TD unstable flames in the linear and non-linear regime. All manifolds are constructed from unstretched flamelets, and differ only in their inlet conditions. In the conventional manifold, FGM-$\phi$, the equivalence ratio is varied at a fixed fuel blend composition. In the stretched-inlet manifolds, the inlet conditions are set such that the flamelets reproduce the theoretical burnt element mass fractions (FGM-$Z_j$), and in addition the burnt enthalpy (FGM-$Z_j/h$ 2D), of stretched flamelets. The 3-D manifold extends FGM-$Z_j/h$ 2D with enthalpy as an independent control variable.

The conventional manifold strongly underpredicts the response to stretch: its Markstein number, maximum growth rate and consumption per unit flame length are much lower than in DC, and its cells are about twice as large. Since an equivalence ratio variation increases both fuel components in proportion, the faster diffusion of hydrogen relative to ammonia, and the resulting change of the elemental composition, is not well represented.

The stretch-based inlet element mass fractions of FGM-$Z_j$ correct the elemental composition under stretch, which significantly reduces the deviations in all quantities. Adding the stretch-based inlet enthalpy in FGM-$Z_j/h$ 2D, i.e., assuming that the enthalpy varies linearly with the element mass fractions as predicted by weak stretch theory, recovers the DC Markstein number, but the growth rate is still underpredicted and the cell size overpredicted. Only the 3-D manifold closely follows the DC dispersion relation, and it reproduces the consumption per unit flame length and the cell size very well. The compute time of simulations using the four manifolds differs by less than $10\%$, and all are $50$ to $70$ times cheaper than DC.

The local thermo-chemical state explains these differences. The hydrogen element mass fraction is transported in all FGM models, and its increase in the leading cells and decrease in the cusps is captured by all of them, which shows that its preferential diffusion is well represented. The oxygen element mass fraction and the enthalpy are retrieved from the 2-D manifolds as a function of $Z_\mathrm{H}$. In DC, both scatter around their mean variation with $Z_\mathrm{H}$, but they differ in their mean: the mean variation of $Z_\mathrm{O}$ follows the stretch-based relation, whereas the enthalpy is on average higher in the reaction zone than predicted by the stretch-based relation, possibly because it is redistributed along the curved front. Hence, the element composition is reasonably represented as a function of $Z_\mathrm{H}$, but the enthalpy has to be an independent control variable to capture the local burning rate of TD unstable ammonia--hydrogen flames.

Two further conclusions follow from these results for the assessment of manifolds. First, the 1-D stretched flames are not sufficient to assess a manifold for TD unstable flames, since FGM-$Z_j/h$ 2D and the 3-D manifold give the same Markstein number, but a different dispersion relation and non-linear burning rate. This does not imply that other flamelets are required: the 3-D manifold consists of the same type of unstretched flamelets, but with enthalpy as an independent control variable. Second, the cell size is directly linked to the linear instability rather than to the Markstein number: FGM-$Z_j/h$ 2D and the 3-D manifold have the same Markstein number, but the 3-D manifold has a higher maximum growth rate and forms smaller cells. The cell size decreases from FGM-$\phi$ to the 3-D manifold in the same order as the maximum growth rate increases, and for DC, the cell size is close to the wavelength of maximum growth. An accurate representation of the linear instability is therefore required not only for the local burning rate, but also for the structure of the cellular front.

The multi-dimensional comparison is limited to a single mixture. A parametric study of 1-D stretched flames over a range of lean equivalence ratios and hydrogen fractions shows that the stretch-based inlet conditions significantly reduce the deviation of the Markstein number for all these mixtures. The approach is not specific to ammonia--hydrogen blends: it only requires the theoretical burnt states of stretched flamelets, and can therefore be applied to any fuel blend with components of different Lewis numbers, such as methane--hydrogen or propane--hydrogen. Future work will apply the approach to other fuel blends, and assess the importance of enthalpy as an independent control variable at elevated pressure and in turbulent flames.

\section*{CRediT authorship contribution statement}

{\bf Stijn N.J. Schepers}: Writing - original draft, Visualization, Software, Methodology, Investigation, Formal analysis, Conceptualization. {\bf Jeroen A. van Oijen}: Writing - review \& editing, Supervision, Funding acquisition, Conceptualization.

\section*{Declaration of competing interest}

The authors declare that they have no known competing financial interests or personal relationships that could have appeared to influence the work reported in this paper.

\section*{Acknowledgments}

This research is part of the HELIOS project ``Stable high hydrogen low NOx combustion in full scale gas turbine combustor at high firing temperatures'' and is supported by the Clean Hydrogen Partnership and its members under Horizon Europe grant agreement No.~101101462. This work used the Dutch national supercomputer Snellius, with computing time funded by NWO (\url{https://doi.org/10.61686/VYCFU09555}).

\section*{Declaration of generative AI and AI-assisted technologies in the manuscript preparation process}

During the preparation of this work the authors used Claude (Anthropic) to assist with data analysis and the editing of the text. After using this tool, the authors reviewed and edited the content as needed and take full responsibility for the content of the published article.

\FloatBarrier

\bibliographystyle{cnf-num}
\bibliography{references}

\begin{thebibliography}{10}
\expandafter\ifx\csname url\endcsname\relax
  \def\url#1{\texttt{#1}}\fi
\expandafter\ifx\csname urlprefix\endcsname\relax\def\urlprefix{URL }\fi
\expandafter\ifx\csname href\endcsname\relax
  \def\href#1#2{#2} \def\path#1{#1}\fi

\bibitem{Kobayashi2019ScienceCombustion}
H.~Kobayashi, A.~Hayakawa, K.~K.~A. Somarathne, E.~C. Okafor, Science and
  technology of ammonia combustion, Proc. Combust. Inst. 37 (2019) 109--133.
\newblock \href {https://doi.org/10.1016/j.proci.2018.09.029}
  {\path{doi:10.1016/j.proci.2018.09.029}}.

\bibitem{ValeraMedina2018AmmoniaPower}
A.~Valera-Medina, H.~Xiao, M.~Owen-Jones, W.~David, P.~Bowen, Ammonia for
  power, Prog. Energy Combust. Sci. 69 (2018) 63--102.
\newblock \href {https://doi.org/10.1016/j.pecs.2018.07.001}
  {\path{doi:10.1016/j.pecs.2018.07.001}}.

\bibitem{Ichikawa2015LaminarPressures}
A.~Ichikawa, A.~Hayakawa, Y.~Kitagawa, K.~Kunkuma Amila~Somarathne, T.~Kudo,
  H.~Kobayashi, Laminar burning velocity and markstein length of
  ammonia/hydrogen/air premixed flames at elevated pressures, Int. J. Hydrogen
  Energy 40 (2015) 9570--9578.
\newblock \href {https://doi.org/10.1016/j.ijhydene.2015.04.024}
  {\path{doi:10.1016/j.ijhydene.2015.04.024}}.

\bibitem{Zitouni2023InfluenceLength}
S.~Zitouni, P.~Brequigny, C.~Mouna{\"{i}}m-Rousselle, Influence of hydrogen and
  methane addition in laminar ammonia premixed flame on burning velocity, lewis
  number and markstein length, Combust. Flame 253 (2023) 112786.
\newblock \href {https://doi.org/10.1016/j.combustflame.2023.112786}
  {\path{doi:10.1016/j.combustflame.2023.112786}}.

\bibitem{Matalon2003HydrodynamicOrders}
M.~Matalon, C.~Cui, J.~K. Bechtold, {Hydrodynamic theory of premixed flames:
  Effects of stoichiometry, variable transport coefficients and arbitrary
  reaction orders}, J. Fluid Mech. 487 (2003) 179--210.

\bibitem{Altantzis2012HydrodynamicFlames}
C.~Altantzis, C.~E. Frouzakis, A.~G. Tomboulides, M.~Matalon, K.~Boulouchos,
  {Hydrodynamic and thermodiffusive instability effects on the evolution of
  laminar planar lean premixed hydrogen flames}, J. Fluid Mech. 700 (2012)
  329--361.

\bibitem{Berger2019CharacteristicFlames}
L.~Berger, K.~Kleinheinz, A.~Attili, H.~Pitsch, {Characteristic patterns of
  thermodiffusively unstable premixed lean hydrogen flames}, Proc. Combust.
  Inst. 37 (2019) 1879--1886.

\bibitem{Berger2022Part1}
L.~Berger, A.~Attili, H.~Pitsch, Intrinsic instabilities in premixed hydrogen
  flames: Parametric variation of pressure, equivalence ratio, and temperature.
  {Part} 1 -- {Dispersion} relations in the linear regime, Combust. Flame 240
  (2022) 111935.
\newblock \href {https://doi.org/10.1016/j.combustflame.2021.111935}
  {\path{doi:10.1016/j.combustflame.2021.111935}}.

\bibitem{Berger2022Part2}
L.~Berger, A.~Attili, H.~Pitsch, Intrinsic instabilities in premixed hydrogen
  flames: Parametric variation of pressure, equivalence ratio, and temperature.
  {Part} 2 -- {Non-linear} regime and flame speed enhancement, Combust. Flame
  240 (2022) 111936.
\newblock \href {https://doi.org/10.1016/j.combustflame.2021.111936}
  {\path{doi:10.1016/j.combustflame.2021.111936}}.

\bibitem{Berger2023FlameFlames}
L.~Berger, M.~Grinberg, B.~J{\"{u}}rgens, P.~E. Lapenna, F.~Creta, A.~Attili,
  H.~Pitsch, {Flame fingers and interactions of hydrodynamic and
  thermodiffusive instabilities in laminar lean hydrogen flames}, Proc.
  Combust. Inst. 39 (2023) 1525--1534.

\bibitem{Creta2020PropagationInstabilities}
F.~Creta, P.~E. Lapenna, R.~Lamioni, N.~Fogla, M.~Matalon, {Propagation of
  premixed flames in the presence of Darrieus–Landau and thermal diffusive
  instabilities}, Combust. Flame 216 (2020) 256--270.

\bibitem{Howarth2022AnFlames}
T.~L. Howarth, A.~J. Aspden, {An empirical characteristic scaling model for
  freely-propagating lean premixed hydrogen flames}, Combust. Flame 237 (3
  2022).

\bibitem{Howarth2023Thermodiffusively-unstablePoints}
T.~L. Howarth, E.~F. Hunt, A.~J. Aspden, {Thermodiffusively-unstable lean
  premixed hydrogen flames: Phenomenology, empirical modelling, and thermal
  leading points}, Combust. Flame 253 (7 2023).

\bibitem{Law2005CellularExperiment}
C.~Law, G.~Jomaas, J.~Bechtold, Cellular instabilities of expanding
  hydrogen/propane spherical flames at elevated pressures: theory and
  experiment, Proc. Combust. Inst. 30 (2005) 159--167.
\newblock \href {https://doi.org/10.1016/j.proci.2004.08.266}
  {\path{doi:10.1016/j.proci.2004.08.266}}.

\bibitem{Dinkelacker2011ModellingApproach}
F.~Dinkelacker, B.~Manickam, S.~Muppala, Modelling and simulation of lean
  premixed turbulent methane/hydrogen/air flames with an effective lewis number
  approach, Combust. Flame 158 (2011) 1742--1749.
\newblock \href {https://doi.org/10.1016/j.combustflame.2010.12.003}
  {\path{doi:10.1016/j.combustflame.2010.12.003}}.

\bibitem{Bouvet2013OnMixtures}
N.~Bouvet, F.~Halter, C.~Chauveau, Y.~Yoon, On the effective lewis number
  formulations for lean hydrogen/hydrocarbon/air mixtures, Int. J. Hydrogen
  Energy 38 (2013) 5949--5960.
\newblock \href {https://doi.org/10.1016/j.ijhydene.2013.02.098}
  {\path{doi:10.1016/j.ijhydene.2013.02.098}}.

\bibitem{Gaucherand2023IntrinsicPressure}
J.~Gaucherand, D.~Laera, C.~Schulze-Netzer, T.~Poinsot, Intrinsic instabilities
  of hydrogen and hydrogen/ammonia premixed flames: Influence of equivalence
  ratio, fuel composition and pressure, Combust. Flame 256 (2023) 112986.
\newblock \href {https://doi.org/10.1016/j.combustflame.2023.112986}
  {\path{doi:10.1016/j.combustflame.2023.112986}}.

\bibitem{Gaucherand2024DNSEffects}
J.~Gaucherand, D.~Laera, C.~Schulze-Netzer, T.~Poinsot, {DNS} of turbulent
  premixed ammonia/hydrogen flames: The impact of thermo-diffusive effects,
  Flow Turbul. Combust. 112 (2024) 587--614.
\newblock \href {https://doi.org/10.1007/s10494-023-00515-1}
  {\path{doi:10.1007/s10494-023-00515-1}}.

\bibitem{Lehmann2025LSA}
T.~Lehmann, L.~Berger, T.~L. Howarth, M.~Gauding, S.~Girhe, B.~B. Dally,
  H.~Pitsch, Comprehensive linear stability analysis for intrinsic
  instabilities in premixed ammonia/hydrogen/air flames, Combust. Flame 273
  (2025) 113927.
\newblock \href {https://doi.org/10.1016/j.combustflame.2024.113927}
  {\path{doi:10.1016/j.combustflame.2024.113927}}.

\bibitem{Lehmann2025NO}
T.~Lehmann, N.~Dimidziev, T.~L. Howarth, M.~Gauding, H.~Pitsch, Effects of
  intrinsic flame instabilities on nitrogen oxide formation in laminar premixed
  ammonia/hydrogen/air flames, Proc. Combust. Inst. 41 (2025) 105961.
\newblock \href {https://doi.org/10.1016/j.proci.2025.105961}
  {\path{doi:10.1016/j.proci.2025.105961}}.

\bibitem{DAlessio2024Soret}
F.~D'Alessio, C.~Matteucci, P.~Lapenna, F.~Creta, Intrinsic instability of lean
  hydrogen/ammonia premixed flames: Influence of {Soret} effect and pressure,
  Fuel Commun. 19 (2024) 100110.

\bibitem{deGoey1999FlameletStretch}
L.~de~Goey, J.~ten Thije~Boonkkamp, A flamelet description of premixed laminar
  flames and the relation with flame stretch, Combust. Flame 119 (1999)
  253--271.

\bibitem{vanOijen2000ModellingManifolds}
J.~A. van Oijen, L.~P. de~Goey, {Modelling of premixed laminar flames using
  flamelet-generated manifolds}, Combust. Sci. Technol. 161 (2000) 113--137.

\bibitem{VanOijen2016}
J.~van Oijen, A.~Donini, R.~Bastiaans, J.~ten Thije~Boonkkamp, L.~de~Goey,
  State-of-the-art in premixed combustion modeling using flamelet generated
  manifolds, Prog. Energy Combust. Sci. 57 (2016) 30--74.
\newblock \href {https://doi.org/10.1016/j.pecs.2016.07.001}
  {\path{doi:10.1016/j.pecs.2016.07.001}}.

\bibitem{Pierce2004Progress-variableCombustion}
C.~D. Pierce, P.~Moin, {Progress-variable approach for large-eddy simulation of
  non-premixed turbulent combustion}, J. Fluid Mech. 504 (2004) 73--97.

\bibitem{Gicquel2000LAMINARDIFFUSION}
O.~Gicquel, N.~Darabiha, D.~Th{\'{e}}venin, {Laminar Premixed Hydrogen/Air
  Counterflow Flame Simulations Using Flame Prolongation of ILDM with
  Differential Diffusion}, Proc. Combust. Inst. 28 (2000) 1901--1908.

\bibitem{vanOijen2002ModellingMethod}
J.~A. van Oijen, L.~P.~H. de~Goey, {Modelling of premixed counterflow flames
  using the flamelet-generated manifold method}, Combust. Theory Model. 6
  (2002) 463--478.

\bibitem{DeSwart2010InclusionManifolds}
J.~A. de~Swart, R.~J. Bastiaans, J.~A. van Oijen, L.~P.~H. de~Goey, R.~S. Cant,
  Inclusion of preferential diffusion in simulations of premixed combustion of
  hydrogen/methane mixtures with flamelet generated manifolds, Flow Turbul.
  Combust. 85 (2010) 473--511.
\newblock \href {https://doi.org/10.1007/s10494-010-9279-y}
  {\path{doi:10.1007/s10494-010-9279-y}}.

\bibitem{Donini2015DifferentialFlames}
A.~Donini, R.~J. Bastiaans, J.~A. van Oijen, L.~P. de~Goey, {Differential
  diffusion effects inclusion with flamelet generated manifold for the modeling
  of stratified premixed cooled flames}, Proc. Combust. Inst. 35 (2015)
  831--837.

\bibitem{Regele2013AFlames}
J.~D. Regele, E.~Knudsen, H.~Pitsch, G.~Blanquart, {A two-equation model for
  non-unity Lewis number differential diffusion in lean premixed laminar
  flames}, Combust. Flame 160 (2013) 240--250.

\bibitem{Schlup2019ReproducingFlames}
J.~Schlup, G.~Blanquart, {Reproducing curvature effects due to differential
  diffusion in tabulated chemistry for premixed flames}, Proc. Combust. Inst.
  37 (2019) 2511--2518.

\bibitem{Abtahizadeh2015DevelopmentFlames}
E.~Abtahizadeh, P.~de~Goey, J.~van Oijen, {Development of a novel
  flamelet-based model to include preferential diffusion effects in
  autoignition of CH4/H2 flames}, Combust. Flame 162 (2015) 4358--4369.

\bibitem{Mukundakumar2021AFlames}
N.~Mukundakumar, D.~Efimov, N.~Beishuizen, J.~van Oijen, {A new preferential
  diffusion model applied to FGM simulations of hydrogen flames}, Combust.
  Theory Model. 25 (2021) 1245--1267.

\bibitem{Zhang2021LargeStretch}
W.~Zhang, S.~Karaca, J.~Wang, Z.~Huang, J.~van Oijen, {Large eddy simulation of
  the Cambridge/Sandia stratified flame with flamelet-generated manifolds:
  Effects of non-unity Lewis numbers and stretch}, Combust. Flame 227 (2021)
  106--119.

\bibitem{Kai2023LESEffect}
R.~Kai, T.~Tokuoka, J.~Nagao, A.~L. Pillai, R.~Kurose, {LES flamelet modeling
  of hydrogen combustion considering preferential diffusion effect}, Int. J.
  Hydrogen Energy 48 (2023) 11086--11101.

\bibitem{Bottler2022FlameletMixtures}
H.~B{\"{o}}ttler, X.~Chen, S.~Xie, A.~Scholtissek, Z.~Chen, C.~Hasse, {Flamelet
  modeling of forced ignition and flame propagation in hydrogen-air mixtures},
  Combust. Flame 243 (9 2022).

\bibitem{PerezSanchez2025AssessmentFlames}
E.~P{\'{e}}rez-S{\'{a}}nchez, E.~Fortes, D.~Mira, Assessment of the flamelet
  generated manifold method with preferential diffusion modeling for partially
  premixed hydrogen flames, Combust. Flame 277 (2025) 114141.
\newblock \href {https://doi.org/10.1016/j.combustflame.2025.114141}
  {\path{doi:10.1016/j.combustflame.2025.114141}}.

\bibitem{Bottler2023FlameletFlames}
H.~B{\"o}ttler, H.~Lulic, M.~Steinhausen, X.~Wen, C.~Hasse, A.~Scholtissek,
  Flamelet modeling of thermo-diffusively unstable hydrogen-air flames, Proc.
  Combust. Inst. 39 (2023) 1567--1576.
\newblock \href {https://doi.org/10.1016/j.proci.2022.07.159}
  {\path{doi:10.1016/j.proci.2022.07.159}}.

\bibitem{Fortes2025AnalysisModel}
E.~M. Fortes, E.~J. P{\'e}rez-S{\'a}nchez, A.~Both, T.~Grenga, D.~Mira,
  Analysis of thermodiffusive instabilities in hydrogen/air premixed flames
  using a tabulated flamelet model, Int. J. Hydrogen Energy 137 (2025)
  247--259.

\bibitem{Schepers2025FGMFlames}
S.~N. Schepers, J.~A. van Oijen, {FGM} modeling of thermo-diffusive unstable
  lean premixed hydrogen--air flames, Combust. Flame 280 (2025) 114332.
\newblock \href {https://doi.org/10.1016/j.combustflame.2025.114332}
  {\path{doi:10.1016/j.combustflame.2025.114332}}.

\bibitem{Kai2024FGMAmmonia}
R.~Kai, T.~Ayukawa, K.~Kinuta, R.~Kurose, Effects of preferential diffusion and
  flame stretch on {FGM} method for numerical simulations of ammonia/air
  premixed combustion, Appl. Energy Combust. Sci. 17 (2024) 100253.

\bibitem{Guo2025FlameletNH3H2N2}
J.~Guo, F.~E. Hern{\'a}ndez-P{\'e}rez, Z.~Liu, H.~G. Im, Flamelet models with
  differential diffusion effects for large eddy simulations of
  ammonia/hydrogen/nitrogen-air partially premixed jet flames, Combust. Flame
  281 (2025) 114464.

\bibitem{Liang2026FGMNH3H2N2}
X.~Liang, Y.~Zhang, D.~Sharma, E.~Wulazibieke, H.~Di, Y.~Cho, Z.~An, J.~Xing,
  R.~Kurose, {FGM} modeling with preferential diffusion for
  {NH$_3$/H$_2$/N$_2$} premixed flames: Flame propagation and near-wall
  quenching, Combust. Flame 293 (2026) 115241.

\bibitem{Wen2022FlamePressure}
X.~Wen, T.~Zirwes, A.~Scholtissek, H.~B{\"{o}}ttler, F.~Zhang, H.~Bockhorn,
  C.~Hasse, Flame structure analysis and composition space modeling of
  thermodiffusively unstable premixed hydrogen flames --- part i: Atmospheric
  pressure, Combust. Flame 238 (2022) 111815.
\newblock \href {https://doi.org/10.1016/j.combustflame.2021.111815}
  {\path{doi:10.1016/j.combustflame.2021.111815}}.

\bibitem{Vreman2009DirectReduction}
A.~Vreman, J.~van Oijen, L.~de~Goey, R.~Bastiaans, Direct numerical simulation
  of hydrogen addition in turbulent premixed {Bunsen} flames using
  flamelet-generated manifold reduction, Int. J. Hydrogen Energy 34 (2009)
  2778--2788.
\newblock \href {https://doi.org/10.1016/j.ijhydene.2009.01.075}
  {\path{doi:10.1016/j.ijhydene.2009.01.075}}.

\bibitem{Somers1994Chem1D}
L.~Somers, The simulation of flat flames with detailed and reduced chemical
  models, Ph.D. thesis, Technische Universiteit Eindhoven (1994).

\bibitem{Stagni2020Ammonia}
A.~Stagni, C.~Cavallotti, S.~Arunthanayothin, Y.~Song, O.~Herbinet,
  F.~Battin-Leclerc, T.~Faravelli, An experimental, theoretical and
  kinetic-modeling study of the gas-phase oxidation of ammonia, React. Chem.
  Eng. 5 (2020) 696--711.
\newblock \href {https://doi.org/10.1039/c9re00429g}
  {\path{doi:10.1039/c9re00429g}}.

\end{thebibliography}

\end{document}